%% file: Main.tex
\documentclass{article}

\usepackage[english]{babel}
\usepackage[utf8]{inputenc}

\usepackage{johd}

\setcitestyle{numbers,square,comma}

\makeatletter
\renewcommand{\@biblabel}[1]{[#1]}
\makeatother
\usepackage{tikz}
\usepackage{xcolor}
\definecolor{Lipurple}{RGB}{160,100,220}
\definecolor{Cgray}{RGB}{110,110,110}
\definecolor{Ored}{RGB}{230,20,20}
\definecolor{Hwhite}{RGB}{240,240,240}

\newcommand{\legendball}[2]{%
  \begin{tikzpicture}[baseline=-0.6ex]
    \shade[ball color=#1] (0,0) circle (0.17cm);
  \end{tikzpicture}\;#2}

\usepackage{subcaption}
\usepackage{graphicx}
\usetikzlibrary{positioning,arrows.meta}
\usepackage{amsmath}
\usepackage[version=4]{mhchem}
\usepackage{siunitx}
\usepackage{float}

\title{Machine-Learned Molecular Dynamics Reveals Temperature-Dependent Solid Electrolyte Interphase Chemistry on Lithium Metal}

\author{
\fontsize{9}{11}\selectfont
Abibat Adekoya-Olowofela$^{a,b}$,
Sukriti Manna$^{a,b}$,
Shola Folarin$^{a,b}$,
Mikhail Trought$^{c}$,
Benjamin Emley$^{c}$,\\
\fontsize{9}{11}\selectfont
Ann Straccia$^{c}$,
Xueping Qin$^{b,*}$,
Avinesh Ojha$^{c,*}$,
Subramanian Sankaranarayanan$^{a,b,*}$\\[0.45em]
{\fontsize{9}{11}\selectfont
\begin{tabular}{@{}c@{}}
$^{a}$Department of Mechanical and Industrial Engineering,
University of Illinois Chicago, Chicago, IL 60607, USA\\
$^{b}$Center for Nanoscale Materials,
Argonne National Laboratory, Lemont, IL 60439, USA\\
$^{c}$Ford Motor Company, Dearborn, Michigan 48124, USA\\[0.3em]
$^{*}$Corresponding authors: xqin@anl.gov; aojha@ford.com; skrssank@uic.edu
\end{tabular}}
}

\date{}

\begin{document}
\maketitle

\begin{abstract}
\noindent
Solid electrolyte interphase (SEI) formation governs the performance and
cycle life of lithium-metal batteries, yet its coupled chemical and structural evolution remains
difficult to resolve at the atomic scale. Here, we use reactive molecular dynamics driven by
a Multi-Atomic Cluster Expansion (MACE) foundation model fine-tuned on a targeted first-principles reference dataset to investigate spontaneous
early-stage SEI formation on Li(001) in contact with an equimolar ethylene
carbonate/dimethyl carbonate (EC/DMC) electrolyte. Simulations spanning 120~ps at 298.15, 318.15, and
333.15~K, with three independent trajectories per temperature, capture competing decomposition
reactions without prescribing reaction pathways. EC is
preferentially consumed, yielding a carbonate-rich interphase dominated by
Li$_2$CO$_3$ alongside EC- and DMC-derived organic carbonates, with
concurrent C$_2$H$_4$ evolution consistent with
two-electron EC ring-opening reduction. Elevated temperature enhances
radical, gaseous, and DMC-derived product populations while retaining broadly similar dominant product families. Despite these compositional changes, the first-shell Li--O and Li--C coordination numbers
remain comparatively insensitive to temperature, whereas Li--Li
coordination number increases from 4.26 at 298.15~K to 4.97 at 333.15~K. The progressive slowing of electrolyte decomposition and
metallic-lithium consumption indicates the onset of interfacial
passivation. These findings connect electrolyte decomposition chemistry with the emerging local structure and passivating behavior of the SEI, demonstrating the potential of fine-tuned foundation models for resolving the collective evolution of reactive nanoscale interfaces beyond the length and time scales routinely accessible to first-principles molecular dynamics. 
\end{abstract}

\noindent\keywords{solid electrolyte interphase; lithium metal batteries; machine-learned interatomic potentials; molecular dynamics; electrolyte decomposition; temperature effects}\\

\noindent\authorroles{For determining author roles, please use following taxonomy: \url{https://credit.niso.org/}. Please list the roles for each author.}

\section{Introduction}
\label{sec:introduction}

Lithium metal is widely regarded as a promising anode for next-generation,
high-energy-density rechargeable batteries because of its exceptionally high
theoretical specific capacity (3860~mAh~g$^{-1}$) and low electrochemical
potential ($-3.04$~V versus the standard hydrogen electrode), enabling substantially higher energy densities than conventional graphite anodes ~\cite{ref:limetal_review,ref:xu2004}. Its practical deployment,
however, remains hindered by dendritic lithium growth, low Coulombic
efficiency, and associated safety concerns, all of which are closely linked to
the properties and evolution of the electrode--electrolyte
interface~\cite{ref:dendrite_review}. 

Central to this interface is the solid electrolyte interphase (SEI), a
passivating film that forms spontaneously as electrolyte components are reduced
at the low potential of the lithium surface, outside their thermodynamic
stability window~\cite{ref:peled1979,ref:peled1997}. Although the SEI originates
from electrolyte instability, its formation is essential for stable battery
operation. An effective SEI should suppress continued electrolyte decomposition
and electron transfer while permitting Li$^{+}$ transport and maintaining
sufficient chemical and mechanical stability during
cycling~\cite{ref:xu2004,ref:wang2018sei}. Its chemical composition, morphology,
and spatial organization therefore strongly influence lithium deposition,
Coulombic efficiency, cycle life, and safety. In carbonate-based electrolytes,
the SEI is often described using a heterogeneous, multilayer picture, with an
inorganic-rich region containing species such as Li$_2$CO$_3$, LiF, and
Li$_2$O closer to the electrode and a more organic-rich region containing
lithium alkyl carbonates and related reduction products toward the electrolyte.
The precise composition and spatial organization, however, depend strongly on electrolyte chemistry and operating conditions~\cite{ref:peled1997,ref:aurbach1999,ref:winter2009,ref:sei_components}.
Mixtures of cyclic and linear carbonates provide a useful model system for
examining this chemistry because the constituent solvents can undergo distinct
reduction reactions and contribute differently to interphase formation. In particular, ethylene carbonate (EC) and dimethyl carbonate (DMC) provide a chemically rich yet well-defined model system for probing competing decomposition pathways and the formation of inorganic and organic SEI products ~\cite{ref:xu2004,ref:ec_dmc}.

Despite decades of experimental investigation, the atomistic mechanisms
governing SEI formation remain incompletely understood. The interphase is thin,
chemically heterogeneous, buried between condensed phases, and highly sensitive
to environmental exposure and characterization conditions, making its evolving
chemistry exceptionally difficult to resolve
directly~\cite{ref:aurbach1999,ref:cryoem}. During the initial
electrode--electrolyte contact, solvent reduction involves bond cleavage and
formation together with short-lived radical and ionic intermediates that
subsequently generate more persistent inorganic and organic
products~\cite{ref:wang2018sei,ref:soto2015}. These transient events are
difficult to reconstruct from ex situ or post-mortem measurements, while even
advanced in situ and cryogenic characterization methods cannot readily follow
individual bond-breaking events throughout the evolving
interface~\cite{ref:cryoem,ref:xps_sei}. Consequently, solvent-specific reactivity, competing decomposition pathways, product formation, and the emergence of interphase structures remain active areas of investigation. Temperature introduces an additional variable because it affects molecular motion, transport, reaction kinetics, and competition among decomposition pathways and can therefore alter the extent and chemical
selectivity of SEI formation~\cite{ref:temperature_sei}. Resolving these effects atomistically requires reactive simulations with sufficient spatial, temporal, and statistical sampling across multiple temperatures.

Computational approaches provide direct access to such atomistic processes, but
established methods involve a fundamental trade-off between chemical accuracy,
system size, and accessible simulation time. Conventional classical force
fields enable large-scale molecular dynamics but generally employ fixed bonding
topologies and therefore cannot describe the bond-breaking and bond-forming
events central to electrolyte decomposition. Reactive force fields such as
ReaxFF introduce environment-dependent bond-order descriptions and have been
applied to SEI formation on lithium surfaces, including studies of EC/DMC decompositions~\cite{ref:kim2011} and temperature-dependent reaction behavior~\cite{ref:gao2024}. Their predictive accuracy and transferability, however, depend strongly on the parameterization and chemical space used during fitting~\cite{ref:ff_general,ref:reaxff,ref:reaxff_sei}. At the other extreme,
\textit{ab initio} molecular dynamics (AIMD), in which atomic forces are
evaluated on the fly from density functional theory (DFT), provides a
first-principles description of reactive chemistry and has yielded important
mechanistic insight into electrolyte reduction and SEI
formation~\cite{ref:leung_aimd,ref:ganesh_aimd}. Its computational cost,
however, typically limits routine simulations of reactive interfaces to systems
containing hundreds of atoms and trajectories on the order of tens of
picoseconds, restricting reactive sampling and making statistical
characterization of the evolving interphase challenging.

Machine-learned interatomic potentials (MLIPs) provide a route to bridge this
gap by learning high-dimensional potential-energy surfaces from
first-principles reference data and evaluating energies and forces at a
fraction of the computational cost of direct
DFT~\cite{ref:behler2007,ref:deringer2019}. Recent equivariant architectures
such as the Multi-Atomic Cluster Expansion (MACE) combine message passing with
many-body representations to achieve high accuracy and data
efficiency~\cite{ref:mace}. The emergence of pretrained foundation models such
as MACE-MP further provides a route to specialize broadly trained models for
target chemistries through fine-tuning, while leveraging representations
learned from chemically diverse reference datasets~\cite{ref:mace_mp}. These developments enable MLIPs to approach the accuracy of their underlying DFT reference method while accessing substantially larger systems and longer trajectories than are routinely feasible with AIMD, making them attractive for reactive electrode--electrolyte simulations. This capability has begun to be exploited for lithium--electrolyte chemistry.
Fine-tuned MACE models have recently been used to compute free-energy profiles
and reaction rates for the ring-opening decomposition of EC in the presence of
lithium, resolving individual reaction pathways and their associated
kinetics~\cite{ref:kundu2025}. Such work demonstrates the potential of foundation-model fine-tuning for lithium-mediated carbonate decomposition, but focuses on specific reaction pathways in a single-solvent system. Comparatively less attention has been given to collective interphase formation at extended lithium-metal interfaces, where multiple decomposition channels compete simultaneously and the resulting product distributions and local structures evolve with temperature. Addressing this regime requires unbiased reactive dynamics together with independent trajectories that allow temperature-dependent trends to be distinguished from trajectory-to-trajectory variability.

Here, we develop and validate a MACE interatomic potential for reactive Li--C--H--O chemistry by fine-tuning a pretrained foundation model against DFT reference data encompassing lithium, electrolyte, and reactive interfacial configurations. We apply the resulting potential to molecular dynamics simulations of a Li(001) surface in contact with an equimolar EC/DMC electrolyte at 298.15, 318.15, and 333.15~K, using three independent trajectories at each temperature. These simulations allow electrolyte decomposition and SEI formation to emerge spontaneously without prescribing reaction pathways. We analyze solvent reactivity, product formation, radical and gaseous intermediates, lithium participation, and local structural environments to determine how the interphase chemistry evolves with temperature. Across the investigated temperature range, electrolyte decomposition proceeds
spontaneously and becomes progressively slower with time, with EC consumed
preferentially relative to DMC and carbonate-containing species emerging as
prominent inorganic products. Li$_2$CO$_3$ formation is accompanied by
C$_2$H$_4$ evolution, consistent with the established two-electron EC reduction
pathway~\cite{ref:ec_dmc,ref:leung2013}. Increasing temperature enhances the
formation of several radical, gaseous, and DMC-derived products while leaving
the Li--O and Li--C first-shell coordination numbers essentially unchanged.
These results demonstrate the ability of fine-tuned machine-learned interatomic
potentials to resolve temperature-dependent reactive chemistry at
lithium--electrolyte interfaces over system sizes and timescales that are
challenging to access using direct first-principles molecular dynamics. The
underlying DFT reference dataset, trained interatomic potential, and molecular
dynamics trajectories are also made available to facilitate reproducibility and
support future development of machine-learned models for reactive
electrochemical interfaces.

%=========================================================
% RESULTS
% ============================================================================

\section{Results}
\label{sec:results}

% ----------------------------------------------------------------------------
\subsection{Validation of the Fine-Tuned MACE Potential}
\label{sec:mace_validation}

\begin{figure}[H]
    \centering
    \includegraphics[width=\linewidth]{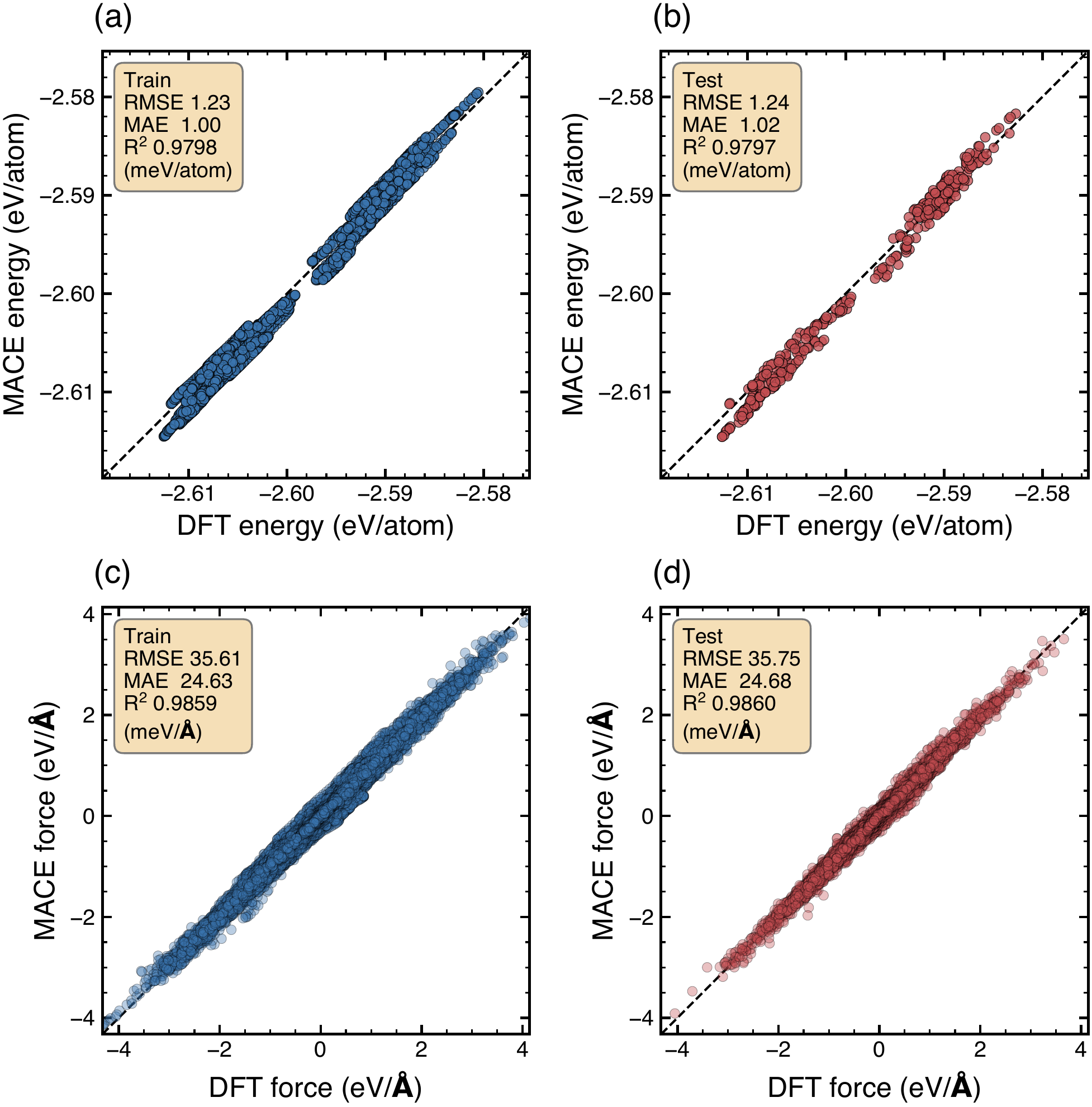}
   \caption{\textbf{Validation of the fine-tuned MACE potential against DFT.}
Parity plots comparing MACE predictions with DFT reference values for
(a) training-set energies, (b) held-out test-set energies,
(c) training-set atomic-force components, and (d) held-out test-set
atomic-force components. Energies are reported per atom, and dashed lines
denote ideal parity.}
    \label{fig:parity}
\end{figure}

The accuracy of the fine-tuned MACE potential was first evaluated against the
density functional theory (DFT) reference data. Figure~\ref{fig:parity}
shows the MACE-predicted energies and atomic forces with the corresponding
DFT values for both the training configurations and an independent held-out
test set. The model reproduces DFT energies with root-mean-square errors (RMSEs) of
1.23 and 1.24~meV~atom$^{-1}$ for the training and test sets, respectively,
with corresponding mean absolute errors (MAEs) of 1.00 and
1.02~meV~atom$^{-1}$. The nearly identical errors for the two datasets indicate
that the accuracy obtained during training is retained for configurations
excluded from optimization. The predicted energies remain closely distributed
around the ideal parity line throughout the sampled energy range. Similarly, the atomic forces show close agreement with the DFT reference
values. Force RMSEs of 35.61 and 35.75~meV~\AA$^{-1}$ are obtained for the
training and test sets, respectively, with corresponding MAEs of 24.63 and
24.68~meV~\AA$^{-1}$. The force components span approximately
$-4$ to $+4$~eV~\AA$^{-1}$ and remain concentrated around the parity line
throughout this range. Overall, the comparable training and test errors indicate no
evident loss of generalization on the held-out configurations and support the
use of the fine-tuned potential for the reactive molecular dynamics
simulations considered below.

% ----------------------------------------------------------------------------
\subsection{Spontaneous Electrolyte Decomposition at the Lithium Surface}
\label{sec:decomposition}

\begin{figure}[htbp]
    \centering
    \includegraphics[width=\linewidth]
    {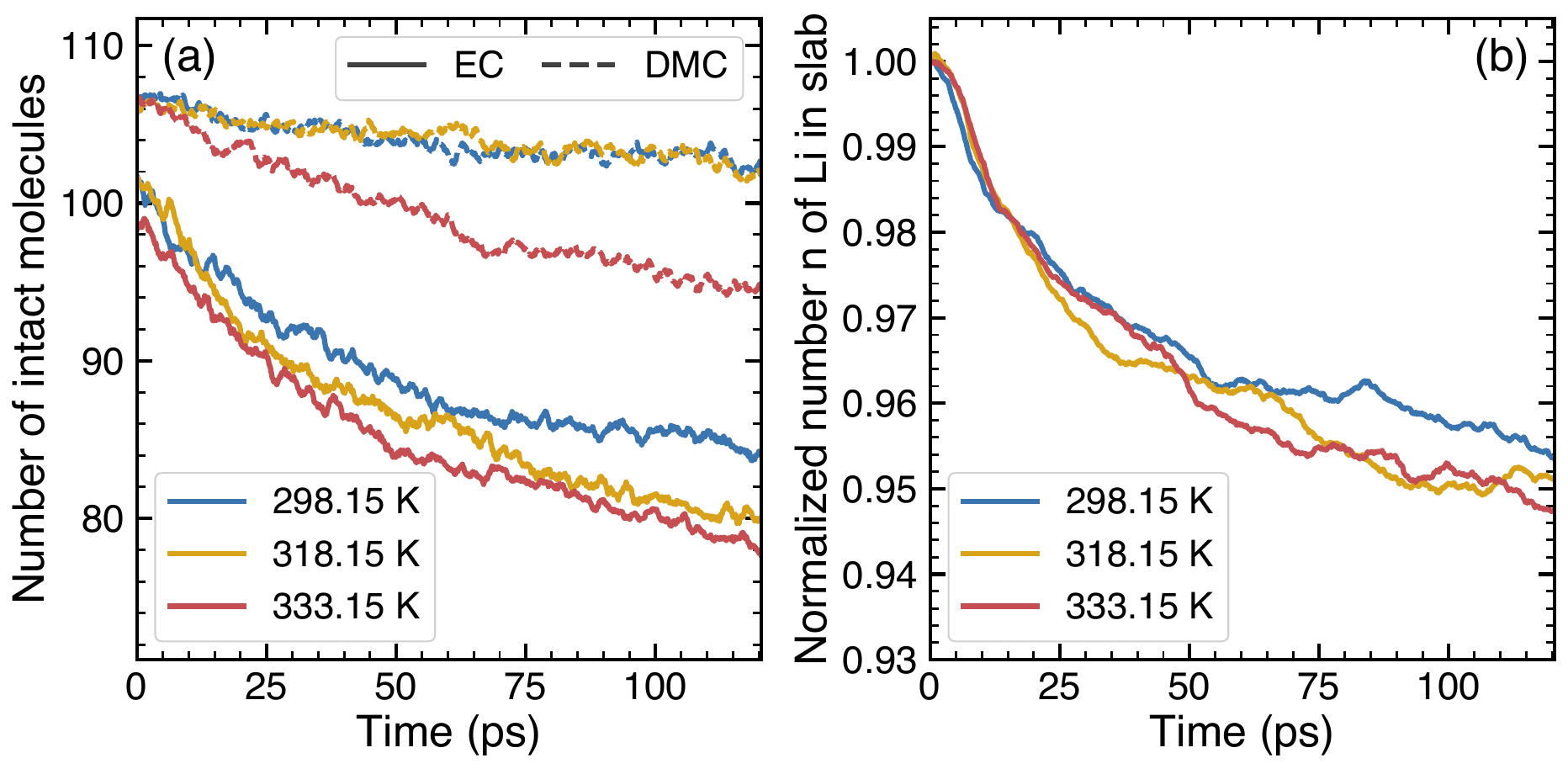}
    \caption{\textbf{Spontaneous electrolyte decomposition and lithium
    consumption at the Li(001)--electrolyte interface.}
    (a) Number of intact EC (solid lines) and DMC (dashed lines) molecules as
    a function of time at 298.15, 318.15, and 333.15~K.
    EC is preferentially consumed relative to DMC at all three temperatures.
    (b) Fraction of the slab Li present at the start of production that retains
    a metallic environment. The progressive slowing of solvent consumption is
    consistent with the onset of interfacial passivation.}
    \label{fig:solvent_consumption}
\end{figure}

Following contact between the EC/DMC electrolyte and the Li(001) surface,
spontaneous electrolyte decomposition is observed at all three temperatures
(Fig.~\ref{fig:solvent_consumption}). No reaction coordinate or prescribed
reaction mechanism is introduced; instead, the chemical transformations emerge
directly from the molecular dynamics trajectories. As shown in Fig.~\ref{fig:solvent_consumption}a, two carbonate solvents exhibit markedly different reactivities. The population of intact EC decreases rapidly during the first several tens of picoseconds and continues to decline more gradually thereafter. In contrast, DMC is substantially more persistent throughout the simulations. At 298.15 and 318.15~K, only modest DMC consumption occurs, whereas a more
pronounced decrease is observed at 333.15~K. EC is therefore preferentially
consumed relative to DMC across the investigated temperature range~\cite{ref:xu2004,ref:ec_dmc,ref:kim2011}. It should be noted that the consumption kinetics are strongly non-linear. EC decomposition is fastest
during the initial portion of the trajectories and progressively slows with
time. This decrease in reaction rate is consistent with the onset of
interfacial passivation as electrolyte-derived products accumulate between
the intact solvent and metallic lithium~\cite{ref:peled1979,ref:wang2018sei}. The continued, although slower, consumption of EC at late times indicates that the interface has not become completely chemically inactive within the simulated 120~ps window.

% Electrolyte decomposition is accompanied by progressive depletion of lithium
% from its original metallic-slab environment
% (Fig.~\ref{fig:solvent_consumption}b). By the end of the simulations, a
% measurable fraction of the initial slab-Li population no longer retains its
% metallic environment. The temperature dependence of this quantity is not
% monotonic, however, and the differences among the three temperatures are
% considerably smaller than those observed for several molecular products (discussed below). Consequently, temperature influences the distribution of reaction products
% more clearly than the net amount of lithium removed from the metallic
% environment over the accessible simulation timescale.

Electrolyte decomposition is accompanied by progressive depletion of lithium
from its metallic-slab environment
(Fig.~\ref{fig:solvent_consumption}b). By the end of the simulations, a
few percent of the slab-Li population present at the start of production no
longer retains its metallic environment. Lithium loss increases with
temperature, following the trend in solvent decomposition, with the clearest
difference between 298.15 and 333.15~K. The differences among the three
temperatures are considerably smaller than those observed for several
molecular products (discussed below). Consequently, temperature influences
the distribution of reaction products more clearly than the net amount of
lithium removed from the metallic environment over the accessible simulation
timescale.

% -------------------------------------------

\subsection{Formation of Inorganic and Organic SEI Components}
\label{sec:products}

\begin{figure}[H]
    \centering
    \includegraphics[width=\linewidth]{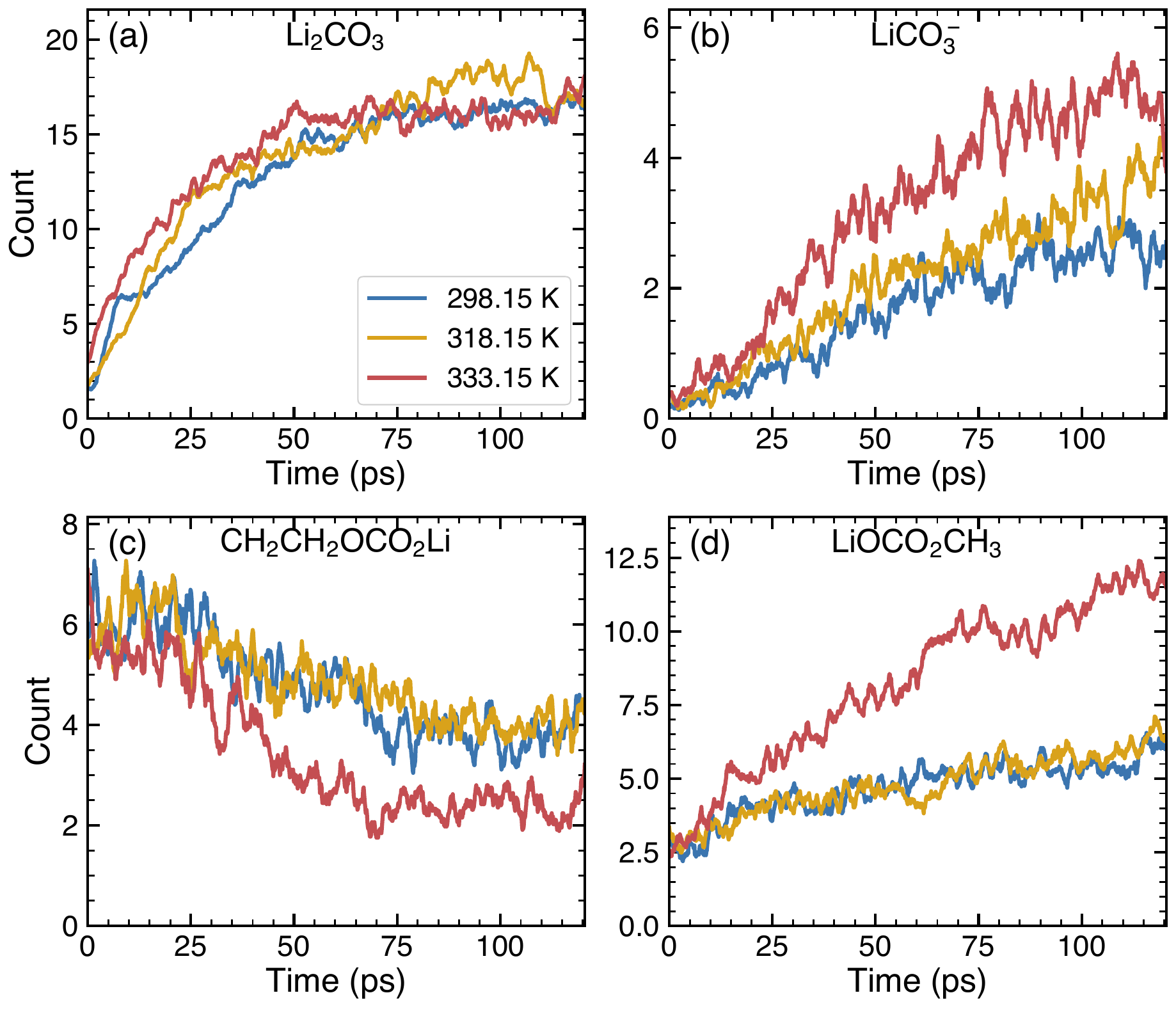}
    \caption{\textbf{Evolution of inorganic and organic carbonate products.}
    Time-dependent populations of (a)~\ce{Li2CO3}, (b)~\ce{LiCO3-},
    (c)~\ce{CH2CH2OCO2Li}, and (d)~\ce{LiOCO2CH3} at 298.15, 318.15,
    and 333.15~K. \ce{Li2CO3} forms rapidly and reaches comparable late-time
    populations across the investigated temperatures, whereas \ce{LiCO3-}
    and the DMC-derived \ce{LiOCO2CH3} show stronger temperature dependence.
    The EC-derived \ce{CH2CH2OCO2Li} reaches an early maximum before
    decreasing, with the strongest decline at 333.15~K.}
    \label{fig:products}
\end{figure}

Electrolyte reduction produces a substantial population of inorganic
carbonate-containing species, with \ce{Li2CO3} as the dominant product and
\ce{LiCO3-} also present (Fig.~\ref{fig:products}a,b). \ce{Li2CO3} forms
rapidly, with most of the increase occurring during the first 40--60~ps,
after which its population begins to level off at approximately 15--18
species. Although the early-time evolution varies somewhat with temperature,
the late-time populations are similar across 298.15--333.15~K. The prominence
of \ce{Li2CO3} in our simulations is consistent with previous experimental
and computational studies of carbonate-based electrolytes, where
\ce{Li2CO3} has been identified as a major inorganic component of the
SEI~\cite{ref:aurbach1999,ref:peled1997,ref:kim2011}. However, \ce{LiCO3-} behaves
differently. Its population increases more gradually throughout the
trajectories and shows a clearer temperature dependence, with the largest
values at 333.15~K, followed by 318.15 and 298.15~K. The simultaneous
presence of \ce{Li2CO3} and \ce{LiCO3-} agrees well with carbonate
environments having different degrees of lithium
coordination~\cite{ref:soto2015}. The population trajectories alone,
however, do not establish a unique conversion sequence between these species,
so their coexistence is not taken as evidence of a specific sequential
reaction pathway.

Beside inorganic species, organic carbonate-containing products form concurrently but evolve differently (Fig.~\ref{fig:products}c,d). Two prominent
products are lithium ethylene monocarbonate (\ce{CH2CH2OCO2Li}) and lithium methyl carbonate (\ce{LiOCO2CH3}). The former is associated with EC ring-opening chemistry, whereas the latter methyl-containing \ce{LiOCO2CH3} is associated with DMC decomposition, consistent with previously reported carbonate reduction
chemistry~\cite{ref:kim2011}. \ce{CH2CH2OCO2Li} forms rapidly and reaches an
early maximum before decreasing, with the strongest decline at 333.15~K.
Its transient population is consistent with further reaction as electrolyte
decomposition proceeds rather than continued accumulation as a terminal
product. In contrast, \ce{LiOCO2CH3} accumulates throughout the trajectories
and shows a pronounced temperature dependence. At 333.15~K, its late-time
population is approximately twice that observed at the two lower
temperatures. This trend closely follows the stronger DMC consumption at
333.15~K and agrees with the reported formation of \ce{LiOCO2CH3} from
DMC-derived interphase chemistry~\cite{ref:lmc_experiment}. Lithium methoxide
(\ce{LiOCH3}) is also observed, but only in trace amounts, with its population
remaining at approximately one species or less (Fig.~\ref{fig:product_summary}).

The product distributions therefore reflect different contributions from EC
and DMC as the interphase develops. EC undergoes more extensive overall
decomposition, while \ce{CH2CH2OCO2Li} is most abundant early in the
trajectory and then declines. DMC is consumed much less at 298.15 and
318.15~K, but its decomposition becomes more pronounced at 333.15~K,
accompanied by substantially greater accumulation of \ce{LiOCO2CH3}.
Temperature also affects the inorganic products differently: the late-time
\ce{Li2CO3} population changes relatively little, whereas \ce{LiCO3-}
continues to increase more strongly at higher temperature. The interphase
composition therefore does not simply scale with the overall extent of
electrolyte decomposition; the relative abundance and persistence of its
carbonate products also change with temperature.

% \begin{figure}[H]
%     \centering

%     \includegraphics[width=\linewidth]{images/inorganic_products (2).pdf}

%     \vspace{1.2ex}

%     \begin{tikzpicture}
%         \node[anchor=south west,inner sep=0] (img) at (0,0)
%             {\includegraphics[width=\linewidth]{images/organic_products (3).pdf}};
%         \begin{scope}[x={(img.south east)},y={(img.north west)}]
%             \fill[white] (0.068,0.870) rectangle (0.140,0.985);
%             \fill[white] (0.545,0.870) rectangle (0.617,0.985);
%             \node[anchor=center,font=\sffamily\Large] at (0.104,0.928) {(c)};
%             \node[anchor=center,font=\sffamily\Large] at (0.581,0.928) {(d)};
%         \end{scope}
%     \end{tikzpicture}

%     \caption{\textbf{Evolution of inorganic and organic carbonate products.}
%     Time-dependent populations of (a)~\ce{Li2CO3}, (b)~\ce{LiCO3-},
%     (c)~\ce{LiOCO2CH3}, and (d)~\ce{CH2CH2OCO2Li} at 298.15, 318.15,
%     and 333.15~K. \ce{Li2CO3} forms rapidly and reaches comparable late-time
%     populations across the investigated temperatures, whereas \ce{LiCO3-}
%     and the DMC-derived \ce{LiOCO2CH3} show stronger temperature dependence.
%     The EC-derived \ce{CH2CH2OCO2Li} reaches an early maximum before
%     decreasing, with the strongest decline at 333.15~K. \textcolor{red}{[2] c and d are overlapping with subfigures; [3] remove the temperature labels in c; [4]since we always discussed CH2CH2OCO2Li first and then LiOCO2CH3, I suggest to switch c and d sequence}}
%     \label{fig:products}
% \end{figure}

% ----------------------------------------------------------------------------

\subsection{Radical Intermediates and Gas Evolution}
\label{sec:radicals_gas}

\begin{figure}[H]
    \centering
    \includegraphics[width=\linewidth]{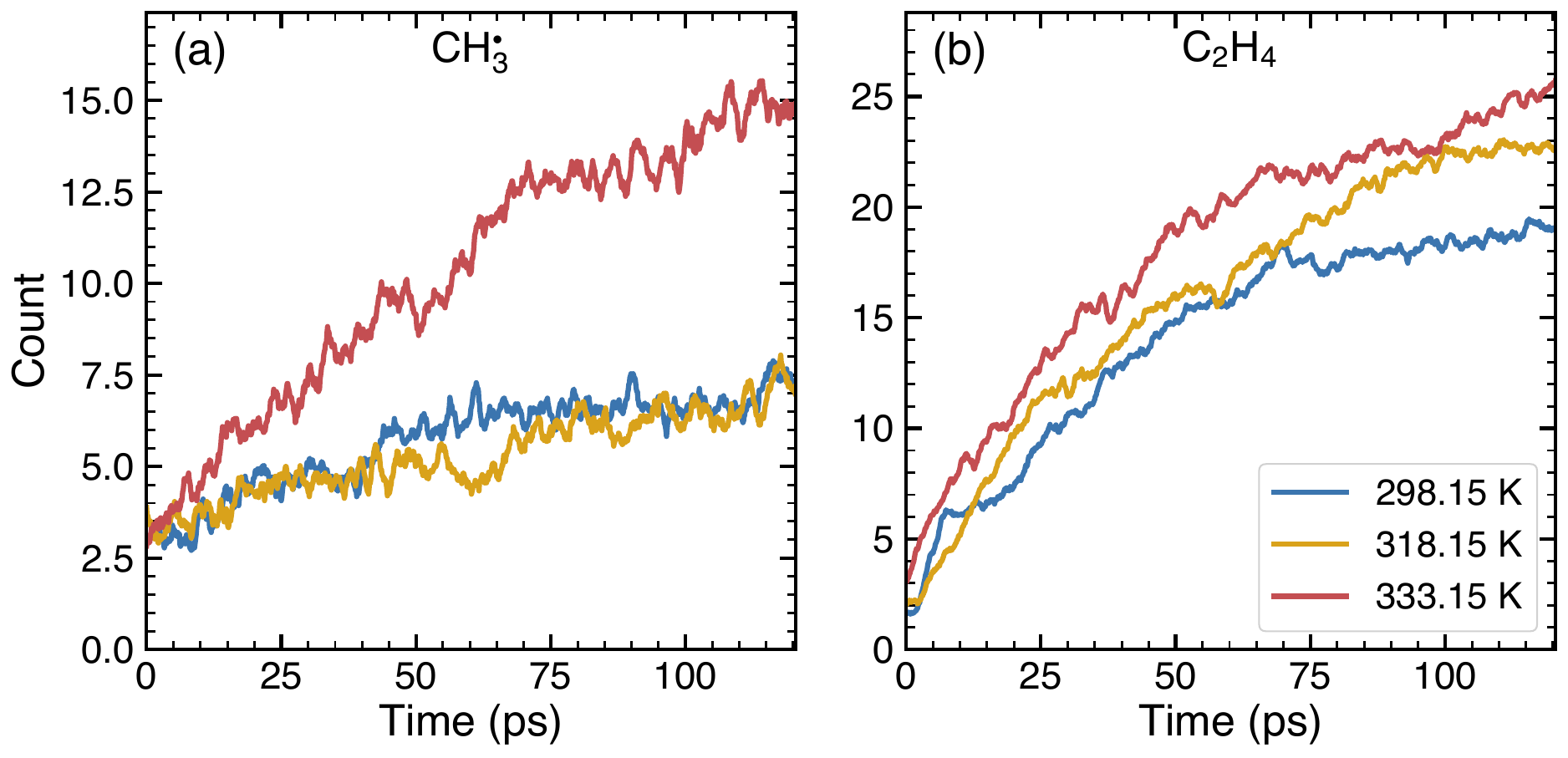}
    \caption{\textbf{Temperature-dependent evolution of a radical intermediate
    and gaseous ethylene.}
    Time-dependent populations of (a)~CH$_3^{\bullet}$ and
    (b)~C$_2$H$_4$ at 298.15, 318.15, and 333.15~K.
    CH$_3^{\bullet}$ is markedly more abundant at 333.15~K, whereas the
    298.15 and 318.15~K populations are similar. C$_2$H$_4$, the dominant
    gaseous product, accumulates throughout the trajectories and reaches its
    highest population at 333.15~K.}
    \label{fig:radicals_gas}
\end{figure}

Reactive intermediates and gaseous products emerge alongside the inorganic
and organic species during electrolyte decompositions. Among radical
intermediates, CH$_3^{\bullet}$ shows a pronounced temperature dependence
(Fig.~\ref{fig:radicals_gas}a). Its population increases over the
trajectories, and both the time-dependent evolution and the peak-population
comparison show greater formation at elevated temperature. In particular,
the median peak population across the three independent trajectories
increases only slightly between 298.15 and 318.15~K before rising markedly at
333.15~K (Fig.~\ref{fig:product_summary}). Free carbonate, CO$_3^{2-}$, is also
observed during decomposition and shows a strong temperature-dependent
increase in its peak population; its time evolution is provided in
Supplementary Fig.~\ref{fig:si_free_carbonate}.

Gas evolution occurs concurrently and is dominated by ethylene
(Fig.~\ref{fig:radicals_gas}b). C$_2$H$_4$ appears during the initial stages
of electrolyte decomposition and continues to accumulate throughout the
trajectories. Its formation increases systematically with temperature, with
approximately 19, 23, and 25 molecules present at the end of the trajectories
at 298.15, 318.15, and 333.15~K, respectively. The trajectory-wise peak
populations show the same temperature ordering, although these peak values
are not directly equivalent to the late-time populations. In comparison,
CO$_2$, CH$_4$, and C$_2$H$_2$ remain minor gaseous products under the
conditions investigated here (Fig.~\ref{fig:product_summary}).

The concurrent depletion of EC and formation of Li$_2$CO$_3$ and
C$_2$H$_4$ are consistent with the well-established two-electron reduction
chemistry of EC~\cite{ref:ec_dmc,ref:leung2013,ref:leung_aimd}, which can be
represented schematically by

\begin{equation}
    \mathrm{EC + 2Li \rightarrow Li_2CO_3 + C_2H_4}.
    \label{eq:ec_reduction}
\end{equation}

Equation~\ref{eq:ec_reduction} represents the overall chemical outcome rather
than an elementary reaction step extracted directly from the trajectories.
Nevertheless, the concurrent EC consumption, carbonate formation, and
ethylene evolution provide a molecular signature consistent with the
above established EC ring-opening reduction pathway. CH$_3^{\bullet}$ responds more
strongly to temperature than the major stable products, particularly at
333.15~K, indicating that elevated temperature has a pronounced effect on
the population of reactive fragments during interphase formation. Together
with the increased C$_2$H$_4$ formation, these results show that higher
temperature increases the extent of electrolyte decomposition while retaining
the same dominant reaction products. As discussed in
Section~\ref{sec:sei-coordination}, this increased decomposition occurs
without a corresponding change in the local coordination environment of
lithium.

% ----------------------------------------------------------------------------

\subsection{Temperature Redistributes the Product Population}
\label{sec:temperature_products}

\begin{figure}[H]
    \centering
    \includegraphics[width=\linewidth]
    {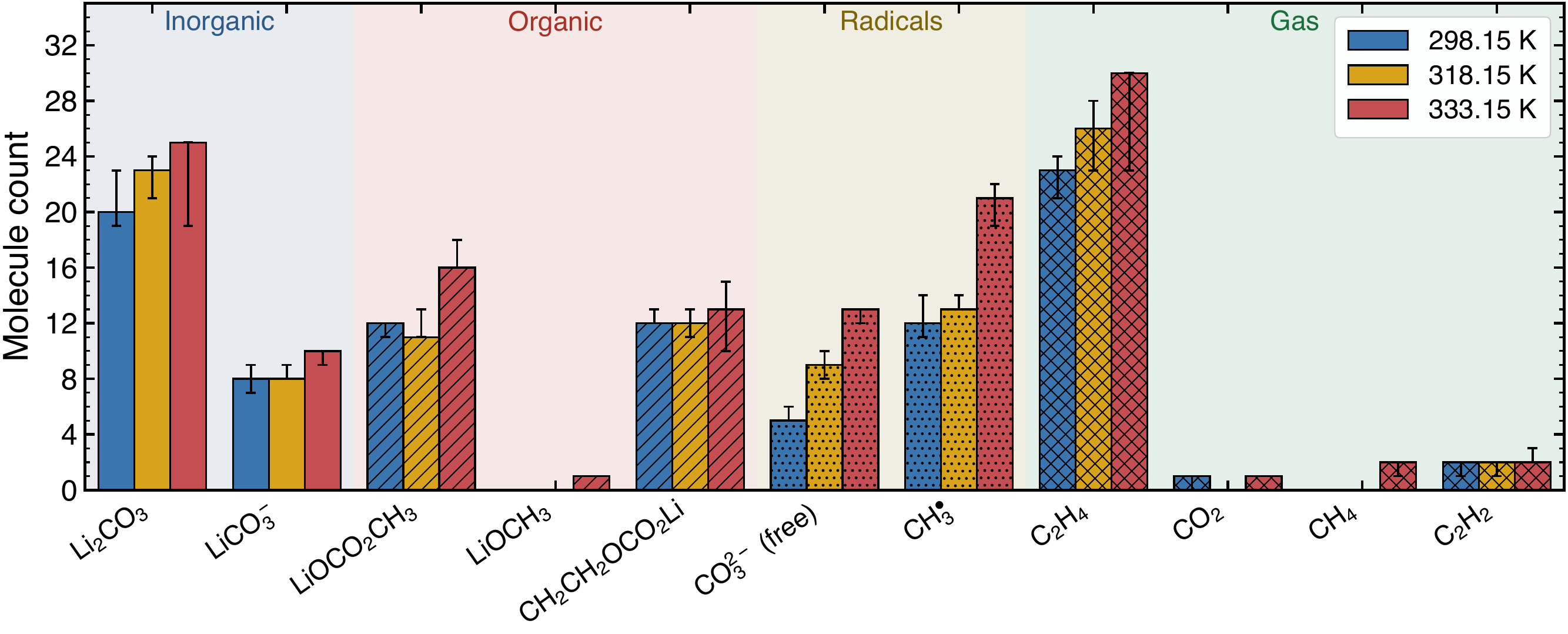}
    \caption{\textbf{Temperature dependence of the major reaction-product
    populations.} Median of the peak populations measured across three independent trajectories for representative inorganic, organic,
    fragment/intermediate, and gaseous species at 298.15, 318.15, and
    333.15~K; whiskers span the minimum and maximum observed across seeds.
    Peak populations are reported so that transient intermediates and minor
    gaseous products remain visible; because these values represent
    trajectory-wise extrema, they are not directly equivalent to the
    late-time populations shown in
    Figs.~\ref{fig:products}--\ref{fig:radicals_gas}.}
    \label{fig:product_summary}
\end{figure}

The collective product statistics reveal that temperature does not affect all
reaction channels uniformly (Fig.~\ref{fig:product_summary}). The same major
families of inorganic, organic, fragment/intermediate, and gaseous products
are observed at all three temperatures, but their relative populations vary
substantially. Firstly, Li$_2$CO$_3$ remains among the most abundant products at all three
temperatures and shows only modest variation in its peak population. In
contrast, LiOCO$_2$CH$_3$, CH$_3$ fragments, and C$_2$H$_4$ show
substantially larger populations at elevated temperature, with the response
particularly pronounced for LiOCO$_2$CH$_3$ and CH$_3$ fragments, where CH$_3$ is one recognized
intermediate in carbonate reduction~\cite{ref:soto2015}. Lithium methyl carbonate is a known product of the reaction
of DMC with metallic lithium~\cite{ref:lmc_experiment}, supporting its
assignment here as a DMC-derived product. Together with the greater DMC
consumption observed at 333.15~K, the increased LiOCO$_2$CH$_3$ population
indicates an enhanced contribution of DMC decomposition at elevated
temperature.

Meanwhile, LiCO$_3^{-}$ exhibits a different temperature response. Its peak population
is comparable at all three temperatures, whereas its late-time population
increases systematically with temperature (Fig.~\ref{fig:products}b).
Because the peak is an extreme value sampled from a fluctuating population,
it is less sensitive than the late-time abundance to the systematic increase
in LiCO$_3^{-}$ formation with temperature. CH$_2$CH$_2$OCO$_2$Li illustrates the complementary behavior of a transient
species. Although it forms readily at all three temperatures, its population
increases during the initial stages of decomposition and subsequently
declines. Consequently, its peak population does not directly represent its
abundance in the late-time interphase. Overall, increasing temperature primarily redistributes reaction flux among
the existing decomposition channels rather than producing a qualitatively
new product spectrum. A similar preservation of the principal product
chemistry despite accelerated decomposition at elevated temperature has been
reported in temperature-accelerated ReaxFF simulations of EC at lithium-metal
interfaces~\cite{ref:gao2024}. In the present EC/DMC system, the dominant
carbonate-forming chemistry persists across the investigated temperature
range, while intermediate, DMC-derived, and gaseous products exhibit the
strongest thermal response.

\section{Local Coordination Environment of the Emerging SEI}
\label{sec:sei-coordination}

To characterize the local coordination environment of lithium within the
evolving SEI, partial radial distribution functions (RDFs), $g(r)$, and the
corresponding running coordination numbers, $n(r)$, were calculated for
Li--O, Li--C, and Li--Li pairs. The analysis focused specifically on lithium
atoms that had detached from the intact metal electrode and entered the
interphase/electrolyte region, thereby excluding metallic Li remaining within
the electrode. Two equivalent definitions of this SEI-lithium population were
considered: (i)~all lithium atoms outside the intact metal slab (``detached
Li''), and (ii)~lithium atoms possessing at least one oxygen or carbon
neighbor within \SI{2.8}{\angstrom} (``reacted Li''). A direct comparison of
the RDFs obtained using these two definitions is provided in Supplementary
Figs.~\ref{fig:si_compare_lio}--\ref{fig:si_compare_lili}. The two definitions
produce nearly indistinguishable RDFs, indicating that detached lithium is
predominantly incorporated into electrolyte-derived interphase species rather
than remaining as loosely dispersed, unreacted Li. For each trajectory, the
RDFs and coordination numbers were averaged over the second half of the
simulation, corresponding to the quasi-steady regime in which SEI growth had
substantially slowed. Statistical averages were then obtained from three
independent simulations initialized with different velocity seeds, with the
standard deviation across the three trajectories used to quantify statistical
uncertainty.

\begin{figure}[H]
\centering
\includegraphics[width=\linewidth]{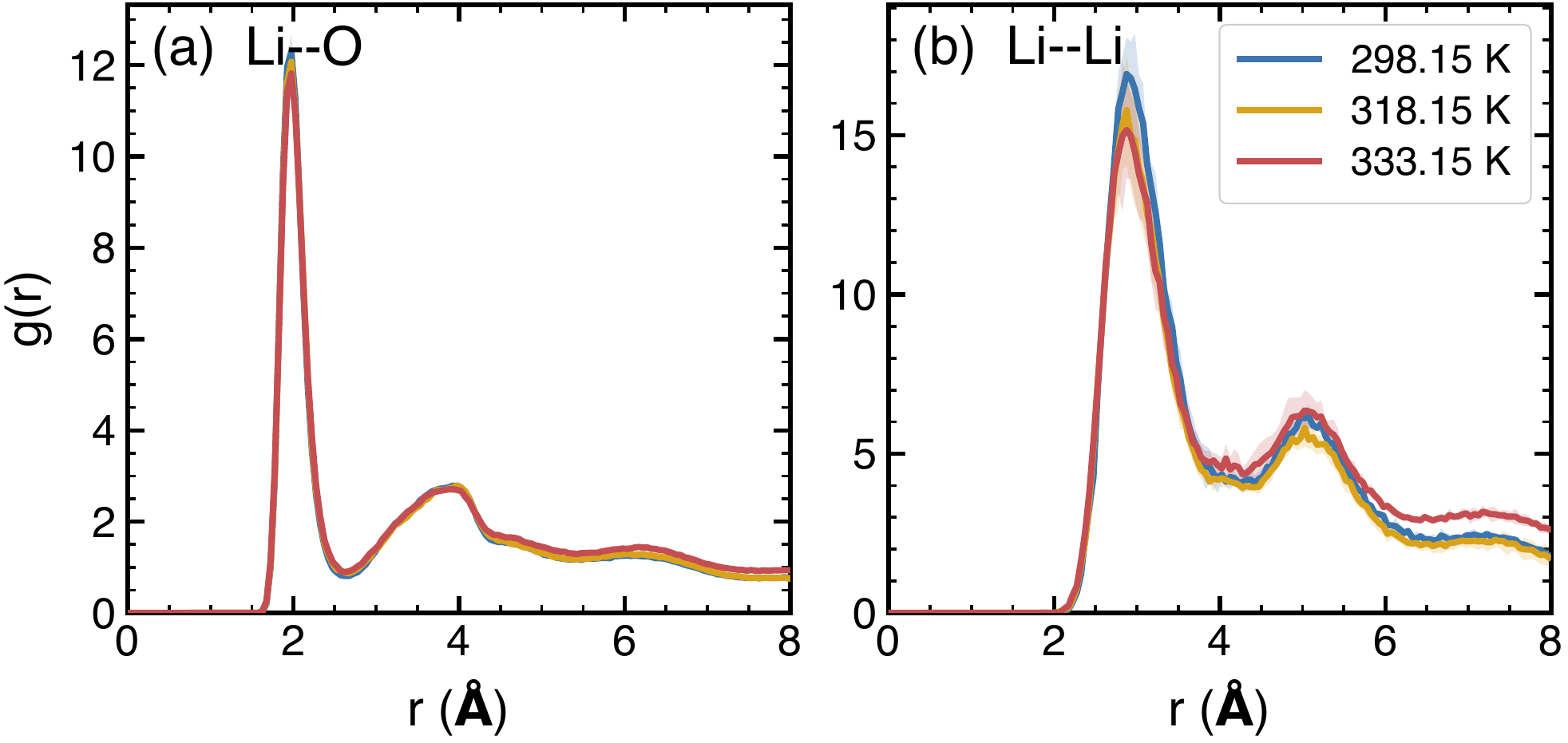}
\caption{\textbf{Temperature dependence of the local lithium environment.}
(a)~Li--O and (b)~Li--Li radial distribution functions for interphase
lithium at 298.15, 318.15, and 333.15~K. The Li--O first-shell maximum
remains centered near 1.98~\AA\ across the investigated temperature range,
while the Li--Li first-shell maximum remains near 2.88~\AA. Shaded regions
represent the standard deviation across three independent simulations. The
corresponding first-shell coordination numbers are reported in
Table~\ref{tab:coordination}.}
\label{fig:coordination_rdf}
\end{figure}

The Li--O RDF exhibits a sharp and well-defined first-shell peak centered at
approximately 1.98~\AA\ at all three temperatures
(Fig.~\ref{fig:coordination_rdf}a), indicating strong coordination between
interphase lithium and oxygen-containing SEI species. The corresponding
first-shell coordination numbers are $3.93 \pm 0.08$, $4.01 \pm 0.07$, and
$3.92 \pm 0.05$ at 298.15, 318.15, and 333.15~K, respectively
(Table~\ref{tab:coordination}), showing that lithium maintains an average
coordination of approximately four oxygen atoms across the investigated
temperature range. The first-peak height decreases only slightly, from
$12.30 \pm 0.39$ at 298.15~K to $11.82 \pm 0.21$ at 333.15~K, while the
peak position remains unchanged. A broader second-shell feature appears near
3.9~\AA, reflecting more distant oxygen environments within the heterogeneous
interphase. The Li--C RDF (Supplementary Fig.~\ref{fig:si_lic_rdf}) shows a
similarly weak temperature dependence. Its first maximum remains near
2.9~\AA, shifting only from 2.88~\AA\ at 298.15 and 318.15~K to
2.92~\AA\ at 333.15~K, while the corresponding coordination numbers remain
essentially unchanged at $4.18 \pm 0.10$, $4.15 \pm 0.10$, and
$4.17 \pm 0.03$. The approximately 0.9~\AA\ separation between the Li--O and
Li--C first-shell distances is consistent with Li--O--C environments in
carbonate-containing species, where lithium coordinates primarily to oxygen
while the associated carbon occupies a more distant shell, rather than
indicating direct Li--C bonding.

The Li--Li RDF shows a clearer temperature response
(Fig.~\ref{fig:coordination_rdf}b). A distinct first-shell peak remains near
2.88~\AA\ at all three temperatures, indicating that the characteristic
short-range Li--Li separation is preserved. The peak height decreases from
$16.92 \pm 1.15$ at 298.15~K to $15.17 \pm 1.51$ at 333.15~K and the
first shell becomes broader. Despite the lower peak, the Li--Li coordination
number increases from $4.26 \pm 0.17$ at 298.15~K to $4.47 \pm 0.24$ at
318.15~K and $4.97 \pm 0.13$ at 333.15~K. The lower and broader RDF peak
therefore does not indicate reduced Li--Li coordination; instead, lithium
neighbors become distributed over a broader range of first-shell separations
while their average number increases. The running coordination-number curves
for all three pair correlations are provided in Supplementary
Fig.~\ref{fig:si_running_cn}. Overall, the Li--O and Li--C coordination
environments remain comparatively stable despite the stronger temperature
dependence of the reaction-product populations, whereas the Li--Li
coordination number increases with temperature. These results indicate that
temperature affects the organization of lithium within the developing
interphase more strongly than its immediate oxygen and carbon coordination
environment.

\begin{table}[H]
\centering
\caption{\textbf{First-shell structural parameters of interphase lithium.}
First-shell peak positions ($r_1$) and coordination numbers ($n_1$) for
Li--O, Li--C, and Li--Li correlations at the investigated temperatures.
Coordination numbers are averaged over three independent simulations, with
uncertainties representing the standard deviation across seeds.}
\label{tab:coordination}
\begin{tabular}{lccc}
\hline
Pair & $T$ (K) & $r_1$ (\AA) & $n_1$ \\
\hline
Li--O  & 298.15 & 1.98 & $3.93 \pm 0.08$ \\
       & 318.15 & 1.98 & $4.01 \pm 0.07$ \\
       & 333.15 & 1.98 & $3.92 \pm 0.05$ \\
\hline
Li--C  & 298.15 & 2.88 & $4.18 \pm 0.10$ \\
       & 318.15 & 2.88 & $4.15 \pm 0.10$ \\
       & 333.15 & 2.92 & $4.17 \pm 0.03$ \\
\hline
Li--Li & 298.15 & 2.88 & $4.26 \pm 0.17$ \\
       & 318.15 & 2.88 & $4.47 \pm 0.24$ \\
       & 333.15 & 2.88 & $4.97 \pm 0.13$ \\
\hline
\end{tabular}
\end{table}

% ----------------------------------------------------------------------------

% ----------------------------------------------------------------------------

\section{Discussion}
\label{sec:discussion}

The simulations presented here demonstrate that a foundation model fine-tuned
on a targeted, system-specific reference dataset can describe the spontaneous
chemistry of a reactive lithium--electrolyte interface without prescribing
reaction coordinates or decomposition pathways. Electrolyte decomposition,
lithium consumption from the electrode, and the formation of carbonate,
alkyl-carbonate, radical, and gaseous products emerge directly from the
molecular dynamics trajectories. The prominent formation of Li$_2$CO$_3$,
lithium-containing organic carbonate species, and ethylene agrees with the
broad chemical picture established for the reduction of carbonate electrolytes
and SEI formation
\cite{ref:peled1997,ref:aurbach1999,ref:winter2009,ref:sei_components}.
This agreement provides a chemically meaningful consistency check
complementary to the quantitative energy and force validation of the
potential.

The preferential consumption of EC relative to DMC reproduces the established tendency of EC to act as an important
film-forming component in carbonate electrolytes
\cite{ref:xu2004,ref:ec_dmc}. In particular, the concurrent formation of
Li$_2$CO$_3$ and C$_2$H$_4$ supports the established two-electron EC
reduction pathway involving ring opening and C--O bond cleavage
\cite{ref:ec_dmc,ref:leung2013,ref:leung_aimd}. The formation of
CH$_2$CH$_2$OCO$_2$Li, which retains the ethylene backbone of EC, further
supports EC-derived interphase chemistry. Its transient population, increasing
during the initial stages of decomposition before subsequently declining,
is consistent with its further conversion as interphase formation proceeds
rather than simple accumulation as a terminal product. While for DMC, its derived chemistry provides an informative comparison with previous
work. The accumulation of the methyl-containing LiOCO$_2$CH$_3$ species,
together with greater DMC consumption at elevated temperature, indicates an
increasing contribution from linear-carbonate decomposition. Experimental
characterization of the reaction between metallic lithium and DMC identified
lithium methyl carbonate as a reaction product, providing independent support
for this assignment \cite{ref:lmc_experiment}. Earlier reactive-force-field
simulations of EC, DMC, and their mixtures on lithium surfaces instead
identified lithium methoxide as a major constituent of DMC-derived films
\cite{ref:kim2011}, whereas LiOCH$_3$ remains a minor species in the present
trajectories. These two studies nevertheless share important features,
including carbonate-rich EC-derived chemistry and transient EC-derived organic
carbonate intermediates. The difference in the relative abundance of
DMC-derived products highlights the sensitivity of competing decomposition
branches to the description of the reactive potential, interfacial
configuration, and simulation conditions. Rather than indicating a wholly
different reaction mechanism, the comparison suggests different branching
among chemically accessible DMC-reduction products. Related carbonate
reduction channels have also been identified in first-principles and
reactive-force-field studies
\cite{ref:leung_aimd,ref:ganesh_aimd,ref:reaxff_sei,ref:soto2015}.

The progressive decrease in the rates of solvent and metallic-lithium
consumption supports the development of interfacial passivation, a defining
function of the SEI \cite{ref:peled1979,ref:wang2018sei}. As
electrolyte-derived products accumulate near the lithium surface, access of
unreacted solvent to the metallic electrode may become increasingly restricted,
providing a plausible explanation for the observed slowing of decomposition.
Within the 120~ps simulation window, however, reaction does not cease
completely. Several populations approach plateau-like behavior, whereas other
products continue to accumulate at reduced rates. The simulations therefore
capture the development of a progressively passivating interphase rather than
a fully mature or stationary SEI.

Analysis of the various inorganic and organic products reveals that temperature affects the individual reaction channels unevenly. Whereas the
Li$_2$CO$_3$ population approaches comparable levels across the investigated
temperatures, LiCO$_3^{-}$, LiOCO$_2$CH$_3$, CH$_3$ fragments, and
C$_2$H$_4$ exhibit stronger temperature dependence. Greater DMC consumption
at elevated temperature is accompanied by increased populations of
methyl-containing products and intermediates, indicating a larger contribution
of DMC decomposition to the developing interphase. Importantly, the principal
classes of products remain similar across the three temperatures. Within the
temperature range and timescale considered here, temperature therefore changes
the relative contributions of the observed decomposition pathways without substantially altering the dominant product families. Reactive-force-field simulations of EC on
lithium metal have likewise reported accelerated decomposition at elevated
temperature while retaining broadly similar dominant products, although
substantially higher temperatures were used in those simulations to accelerate
reactive sampling \cite{ref:gao2024}. The present calculations instead probe
298.15--333.15~K, allowing temperature-dependent changes to be examined over
a range much closer to practical operating conditions. The observed
temperature sensitivity is also compatible with experimental evidence that
temperature can alter SEI composition and morphology in carbonate
electrolytes \cite{ref:temperature_sei}.

Against these changes in product populations, the first-shell chemical coordination of interphase lithium is comparatively robust. The Li--O first-shell maximum remains near 1.98~\AA, with approximately four oxygen neighbors per lithium atom across all three temperatures. This local environment is consistent with previous simulations of amorphous lithium alkyl carbonates, which reported a most probable Li--O separation of 1.98~\AA\ and coordination numbers of 4.5--4.7 \cite{ref:borodin_alkylcarbonate}, as well as crystallographic characterization of lithium alkyl carbonate SEI components, where Li--O distances are typically around 2~\AA\ \cite{ref:sei_components}. The somewhat lower coordination number obtained here likely reflects the chemically heterogeneous nature of the simulated interphase, which contains inorganic, organic, and transient species rather than a single alkyl-carbonate phase. The Li--C first-shell coordination is similarly insensitive to temperature, although the decreasing RDF peak amplitude at nearly constant coordination indicates a broader distribution of Li--C separations. In contrast, Li--Li organization shows a clearer temperature dependence: while the characteristic first-shell distance remains near 2.88~\AA, the coordination number increases from $4.26 \pm 0.17$ at 298.15~K to $4.97 \pm 0.13$ at 333.15~K. These values are broadly consistent with previous simulations of amorphous lithium alkyl carbonates, which reported Li--Li separations near 3~\AA\ and approximately four lithium neighbors within 4~\AA\ \cite{ref:borodin_alkylcarbonate}. Thus, these results indicate that temperature-dependent changes in interphase composition are accompanied by a reorganization of local lithium--lithium environments, while the average first-shell chemical coordination of interphase lithium remains comparatively robust.

The present approach complements recent MACE-based work on lithium-mediated
carbonate decomposition. Kundu \textit{et al.} used a fine-tuned MACE model
together with enhanced sampling to resolve free-energy profiles and reaction
kinetics for specific EC-decomposition pathways
\cite{ref:kundu2025}. Such reaction-coordinate-based calculations provide
detailed information about elementary activation processes and reaction rates.
The unbiased trajectories considered here address a different but
complementary regime: multiple EC- and DMC-derived reactions compete
simultaneously while the composition and local structure of the interphase
evolve. These complementary approaches illustrate how machine-learned potentials
can connect elementary reaction mechanisms with the collective interfacial
chemistry that emerges over longer trajectories and larger systems. 

Several limitations define the scope of the present findings. The 120~ps
trajectories describe early-stage interphase formation and the development of
interfacial passivation rather than the structure and composition of a fully
mature SEI; the reported product populations should therefore not be
interpreted as converged long-time compositions. The simulated electrolyte
contains no lithium salt. In practical carbonate electrolytes, LiPF$_6$
decomposition introduces fluorine- and phosphorus-containing products,
including LiF, that can contribute substantially to the interphase
\cite{ref:aurbach1999,ref:winter2009}; such chemistry is absent by construction
from the present Li--C--H--O system. No external electrochemical potential was
imposed, so the simulations probe spontaneous reduction arising from direct
lithium--electrolyte contact rather than explicitly potential-controlled
electrochemical conditions. Finally, the present structural analysis characterizes coordination averaged over the interphase and does not resolve possible depth-dependent variations in composition and local structure.

Beyond these physical limitations, the predicted reaction dynamics is also subject to uncertainties associated with the electronic-structure reference and finite trajectory sampling. The reference
data were generated using PBE-based DFT, and recent calculations of lithium-mediated EC decomposition have demonstrated
substantial sensitivity of predicted reaction barriers and kinetics to the
underlying exchange--correlation treatment~\cite{ref:kundu2025}. Absolute reaction timescales obtained here
should therefore be interpreted cautiously. Because all temperatures were
evaluated using the same trained potential, the observed relative trends
provide internally consistent comparisons within this model but should
not be interpreted as quantitatively exact temperature-dependent
rate constants. Three independent trajectories per temperature
provide a measure of trajectory-to-trajectory variability and support the
better-resolved trends in product populations and Li--Li coordination, whereas
smaller changes, including some RDF peak-amplitude differences and the total
extent of lithium extraction, remain less well resolved. 

These limitations suggest several extensions of the present framework. Inclusion of LiPF$_6$ would introduce fluorine- and phosphorus-containing reaction pathways and provide a more complete representation of practical carbonate-electrolyte SEI chemistry. Longer simulations combined with depth-resolved compositional and structural analyses could establish whether the emerging heterogeneity develops into persistent spatial organization as the interphase matures. Further assessment of the sensitivity of reaction energetics to the underlying electronic-structure reference, together with increased trajectory sampling, would help establish the robustness of the predicted reaction dynamics. Extension to other electrolyte compositions and electrode materials would further test the transferability of the approach.

\section{Conclusions}
\label{sec:conclusions}

This work establishes an atomistic picture of how competing electrolyte
decomposition reactions collectively govern the early-stage evolution
of the SEI on lithium metal. Reactive molecular dynamics driven by a
fine-tuned MACE foundation model reveals that, although temperature
modulates the relative contributions of EC- and DMC-derived reaction
pathways, the developing interphase retains a predominantly
carbonate-rich composition across the investigated temperature range.
The persistence of similar first-shell Li--O and Li--C coordination
environments, despite changes in product distributions and increased
Li--Li coordination, suggests that the local chemical coordination
of lithium is comparatively robust, while its local structural
organization is more sensitive to temperature. Furthermore, the
progressive reduction in electrolyte decomposition and metallic-lithium
consumption suggests that the accumulation of reaction products is
accompanied by the emergence of interfacial passivation, even within
the early stages of SEI formation.

Beyond the specific lithium-metal/carbonate-electrolyte system
investigated here, these results highlight the importance of
considering reaction chemistry, local structural organization, and
interfacial functionality within a unified atomistic framework.
The combination of targeted first-principles sampling, foundation-model
fine-tuning, and large-scale reactive molecular dynamics offers a
route toward mechanistic understanding of chemically evolving
nanoscale interfaces beyond the length and time scales routinely
accessible to direct first-principles molecular dynamics. This
framework provides a basis for future investigations of how electrolyte
composition, electrode chemistry, and electrochemical conditions
influence interphase formation and evolution.

\section{Methods}
\label{sec:methods}

% =====================================================================
\subsection{AIMD sampling of electrolyte--lithium interactions}
\label{sec:methods_aimd}

To sample electrolyte--electrode configurations for fine-tuning the
machine-learned interatomic potential, \textit{ab initio} molecular dynamics
(AIMD) simulations were performed using the Vienna \textit{Ab initio}
Simulation Package (VASP)~\cite{ref:vasp1,ref:vasp2}. Separate AIMD
simulations were carried out for ethylene carbonate (EC) and dimethyl
carbonate (DMC) adsorbed on a four-layer Li(001) slab. For each solvent,
multiple initial adsorption sites and molecular orientations were considered
to sample a diverse range of interfacial configurations. A vacuum region of
20~\AA\ was introduced along the surface-normal direction to minimize
interactions between periodic slab images. The bottom two lithium layers were
held fixed, while the upper two layers and the adsorbed solvent molecule were
allowed to evolve dynamically.

% TODO before submission: confirm the AIMD temperature and exact k-point
% sampling with Xueping rather than inferring them from the draft.
The AIMD simulations were carried out in the canonical (NVT) ensemble using
a Nos\'e--Hoover thermostat at 300~K, with a timestep of 1~fs and
a trajectory length of 5000 steps (5~ps) per system. Electronic-structure
calculations were performed within density functional theory using the
projector augmented-wave (PAW) method~\cite{ref:paw,ref:paw2} and the Perdew--Burke--Ernzerhof (PBE)~\cite{ref:pbe}
generalized-gradient approximation for exchange and correlation. A plane-wave energy cutoff of 540~eV was used,
together with a $\Gamma$-centered Monkhorst--Pack mesh corresponding to a
k-point density of approximately 1000 per reciprocal atom, with a single
k-point along the surface-normal direction. Electronic self-consistency was
converged to $10^{-6}$~eV, and Grimme's D3 dispersion correction~\cite{ref:d3} was
included to account for dispersion interactions between the lithium surface
and solvent molecules.

Atomic positions, total energies, and forces were extracted from the AIMD
trajectories to construct the system-specific reference dataset used to
fine-tune the MACE machine-learned interatomic potential.

% =====================================================================
\subsection{MACE potential development}
\label{sec:methods_mace}

\subsubsection{Model architecture}

The machine-learned interatomic potential was developed within the
Multi-Atomic Cluster Expansion (MACE) framework~\cite{ref:mace,ref:mace_mp}
by fine-tuning the pretrained MACE-MP medium foundation model. The loaded
foundation model comprises two message-passing interaction layers with hidden
irreducible representations of
$128{\times}0\mathrm{e} + 128{\times}1\mathrm{o}$ and a correlation order of
three, corresponding to four-body features within each interaction layer.
Atomic environments are expanded in spherical harmonics up to $l=3$ using a
radial cutoff of 6.0~\AA\ per interaction layer, giving an effective receptive
field of 12~\AA. Interatomic distances are represented using ten trainable
Bessel radial basis functions with a polynomial cutoff of order $p=5$. The
model included Li, H, C, and O, with atomic numbers $[3,1,6,8]$, and used the
atomic reference energies inherited from the pretrained foundation model. 

Multihead fine-tuning was employed using the system-specific Li--C--H--O
dataset together with configurations sampled from the MACE-MP pretraining
dataset. A total of 30{,}000 pretraining configurations were included
through the replay head during fine-tuning. This strategy was used to retain
information from the pretrained representation while adapting the potential
to the target Li--EC/DMC chemical environments.

% ---------------------------------------------------------------------
\subsubsection{Training procedure}

The system-specific dataset consisted of 3{,}060 training configurations,
with an additional 350 configurations retained as an independent held-out
test set. During training, 5\% of the system-specific training
configurations were reserved for validation. Reference total energies and
atomic forces were included in the training objective.

Training was performed with the Adam optimizer in double precision using a
batch size of 10 and an initial learning rate of $1\times10^{-4}$. During the
initial training stage, the energy and force contributions to the loss
function were assigned weights of 1 and 100, respectively. Stochastic weight
averaging (SWA) was enabled beginning at epoch 10, with energy and force
weights of 10 and 100, respectively, during the SWA stage. An exponential
moving average (EMA) of the model parameters was applied during training.
Training was performed for a maximum of 15 epochs using a random seed of 3.

% TODO before submission: verify the EMA decay directly from the training
% command/log. latest.tex listed 0.99, whereas main_v0.tex listed 0.99999.
% Also verify whether stress was actually included during the SWA stage.
% It has not been stated here because latest.tex describes the training
% objective as energies and forces only.

% ---------------------------------------------------------------------
\subsubsection{Model validation}

The predictive accuracy of the fine-tuned MACE potential was evaluated
using the training dataset and the independent held-out test set. Model
performance was quantified using the root-mean-square error (RMSE) and mean
absolute error (MAE) of the energy per atom and Cartesian force components.
The corresponding energy and force errors and parity analysis are reported
in the Results section. On the held-out test set, the per-element force RMSEs
were 27.0, 28.9, 81.1, and 76.6~meV~\AA$^{-1}$ for Li, H, C, and O,
respectively.

% =====================================================================
\subsection{Molecular dynamics simulations}
\label{sec:methods_md}

Molecular dynamics simulations were performed in LAMMPS~\cite{ref:lammps}
using the fine-tuned MACE interatomic potential through the
\texttt{MLIAP/Kokkos} interface. Simulations used \texttt{metal} units and
\texttt{atomic} atom style. The interfacial system consisted of a Li(001) slab containing 1152 lithium
atoms in contact with a binary ethylene carbonate/dimethyl carbonate
(EC/DMC) electrolyte containing 110 EC and 110 DMC molecules, corresponding
to a 1:1 molar ratio. The lithium slab and electrolyte were equilibrated
separately before construction of the interfacial system. The initial
electrolyte configuration was generated using Packmol~\cite{ref:packmol}, and an initial separation of approximately
4~\AA\ was introduced between the electrolyte and the lithium surface.

The resulting interfacial system contained 3572 atoms in a simulation cell
of dimensions $28.08 \times 28.08 \times 77.56$~\AA$^3$. Periodic boundary
conditions were applied in the lateral ($x$ and $y$) directions, while the
surface-normal ($z$) direction was non-periodic
(\texttt{boundary p p f}) and bounded by reflective walls. Simulations were performed at 298.15, 318.15, and 333.15~K. At each
temperature, three independent trajectories were generated using different
initial velocity seeds. Each combined electrode--electrolyte system was
initialized at 50~K and heated to the target temperature in the canonical
(NVT) ensemble over 100{,}000 timesteps (10~ps). The system was subsequently
propagated at the target temperature in the NVT ensemble using a
Nos\'e--Hoover thermostat with a damping constant of 0.1~ps. A timestep of
0.1~fs was used throughout the simulations. The production simulations were propagated for 120~ps. Atomic
configurations were saved every 0.1~ps for subsequent analysis. The
resulting trajectories were used to analyze solvent consumption, lithium
consumption from the metallic electrode, reaction-product populations, and
the local structural environment of lithium incorporated into the
developing interphase.

\begin{figure}[H]
\centering
\begin{minipage}[c]{0.86\linewidth}
  \centering
  \includegraphics[width=\linewidth]{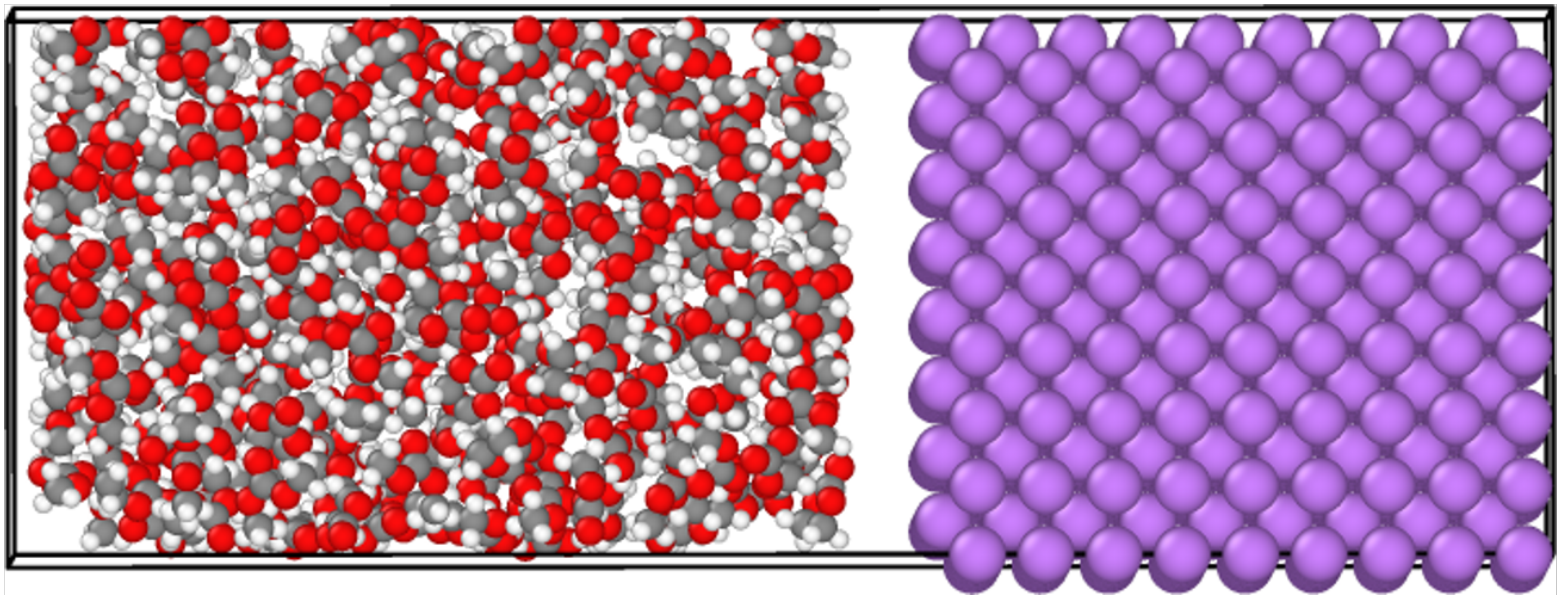}
\end{minipage}\hfill
\begin{minipage}[c]{0.12\linewidth}
  \centering
  \legendball{Lipurple}{Li}\\[6pt]
  \legendball{Cgray}{C}\\[6pt]
  \legendball{Ored}{O}\\[6pt]
  \legendball{Hwhite}{H}
\end{minipage}
\caption{\textbf{Initial electrode--electrolyte simulation configuration.}
Li(001) slab in contact with the binary EC/DMC electrolyte used in the
reactive molecular dynamics simulations.}
\label{fig:setup}
\end{figure}

% =====================================================================
\subsection{Species identification and structural analysis}
\label{sec:methods_species}

Reaction products were identified from the molecular dynamics trajectories
using a graph-based connectivity analysis applied independently to each
saved configuration. Covalent bonds between non-lithium atoms (C, H, and O)
were assigned using element-pair distance cutoffs based on their covalent
radii. Lithium was treated separately because of the predominantly ionic
character of its interactions with electrolyte-derived species.
Li-containing species were identified using local Li--O and Li--C
coordination together with the connectivity of the corresponding molecular
fragments. Each configuration was represented as a graph in which atoms corresponded
to nodes and bonds to edges. Connected components were classified according
to their elemental composition and bonding topology into intact solvent
molecules, inorganic products, organic products, radical or ionic
intermediates, and gaseous species. Species populations were determined for
each saved configuration to obtain their temporal evolution.

Lithium consumption from the electrode was quantified by distinguishing
lithium atoms belonging to the intact metallic slab from those detached
from the electrode. The metallic region was identified from the lithium
number-density profile along the surface-normal direction. The profile was
smoothed using a 3~\AA\ boxcar filter, and the metallic region was defined
as the contiguous region surrounding the density maximum in which the
smoothed density exceeded 40\% of its maximum value. The resulting boundary
was extended by 2~\AA\ on either side to reduce misclassification of atoms
belonging to the outermost crystalline layers. Lithium atoms outside this
region were classified as detached from the metallic electrode. The
time-dependent population of lithium remaining within the metallic region
was used to quantify lithium consumption during interfacial reactions.

For local structural analysis, interphase lithium was defined as detached
lithium possessing at least one oxygen or carbon neighbor within 2.8~\AA.
As a consistency check, RDFs obtained using all detached lithium atoms were
compared with those obtained using this coordination-based definition and were
found to be essentially indistinguishable, indicating that detached lithium is
predominantly incorporated into electrolyte-derived interphase environments.
Partial radial distribution functions, $g(r)$, were calculated for Li--O,
Li--C, and Li--Li pairs using the minimum-image convention. A radial bin
width of 0.05~\AA\ was used, and the distributions were evaluated to a
maximum separation of 8~\AA. Pair counts were normalized by the number
density of the corresponding target species in the analyzed region.
Running coordination profiles, $n(r)$, were obtained as the cumulative
number of neighboring atoms per reference lithium atom.

Structural quantities were evaluated independently for each production
trajectory over its second half (60--120~ps). Every fifth stored
configuration was sampled, corresponding to a temporal interval of 0.5~ps
between analyzed configurations. The radial distribution functions and
running coordination profiles were first averaged across the three
independent trajectories at each temperature. For each pair correlation,
the first-shell peak position was identified from the primary maximum of
the averaged $g(r)$, and the first-shell boundary was defined by the first
minimum following this maximum. The first-shell coordination number was
evaluated from the averaged $n(r)$ at this boundary. Uncertainties in the
reported coordination numbers represent the standard deviation across the
three independent trajectories evaluated at the same first-shell boundary.

\section*{Data availability}
The density functional theory reference dataset used to fine-tune the
interatomic potential, comprising the 3{,}060 training and 350 held-out test
configurations with their total energies and atomic forces, the fine-tuned
MACE model parameters, and the molecular dynamics trajectories underlying the
results reported here will be deposited in a public repository and made
available upon publication.

\section*{Code availability}
All simulations were performed using publicly available software packages:
VASP~\cite{ref:vasp1,ref:vasp2} for the first-principles calculations,
MACE~\cite{ref:mace,ref:mace_mp} for potential fine-tuning, Packmol~\cite{ref:packmol}
for electrolyte configuration generation, and LAMMPS~\cite{ref:lammps} for the
molecular dynamics simulations.The
species-identification and structural-analysis procedures are described in
full in the Methods section.

\section*{Acknowledgements}
This work was supported by the U.S. Department of Energy (DOE), Office of Energy Efficiency and Renewable Energy (EERE), through the High-Performance Computing for Energy Innovation (HPC4EI) program.
Work performed at the Center for Nanoscale Materials, a U.S. Department of Energy Office of Science User Facility, was
supported by the U.S. DOE, Office of Basic Energy Sciences, under Contract No. DE-AC02-06CH11357.
Computational support was provided by the National Energy Research Scientific Computing Center
(NERSC), a DOE Office of Science User Facility under Contract DE-AC02-05CH11231, as well as by the
Laboratory Computing Resource Center (LCRC) at Argonne National Laboratory. 

\section*{Competing interests}
The authors have no competing interests to declare.

\bibliographystyle{unsrt}
\bibliography{bib}

\end{document}

\begin{center}

{\Large\bfseries Supporting Information\par}
\vspace{8pt}

{\large\bfseries
Machine-Learned Molecular Dynamics Reveals Temperature-Dependent
Solid Electrolyte Interphase Chemistry on Lithium Metal\par}
\vspace{12pt}

{\normalsize
Abibat Adekoya-Olowofela$^{a,b}$,
Sukriti Manna$^{a,b}$,
Shola Folarin$^{a,b}$,
Mikhail Trought$^{c}$,
Benjamin Emley$^{c}$,
Ann Straccia$^{c}$,
Xueping Qin$^{b,*}$,
Avinesh Ojha$^{c,*}$,
and Subramanian Sankaranarayanan$^{a,b,*}$\par}
\vspace{8pt}

{\fontsize{9}{11}\selectfont\itshape

$^{a}$Department of Mechanical and Industrial Engineering,
University of Illinois Chicago, Chicago, IL 60607, USA\par

\vspace{3pt}

$^{b}$Center for Nanoscale Materials,
Argonne National Laboratory, Lemont, IL 60439, USA\par

\vspace{3pt}

$^{c}$Ford Motor Company, Dearborn, Michigan 48124, USA\par}

\vspace{8pt}

{\small
$^{*}$Corresponding authors: xqin@anl.gov;
aojha@ford.com; skrssank@uic.edu\par}

\end{center}

\vspace{1em}

% ============================================================
\section{Additional Product Populations}
% ============================================================

\begin{figure}[H]
\centering
\includegraphics[width=0.65\linewidth]{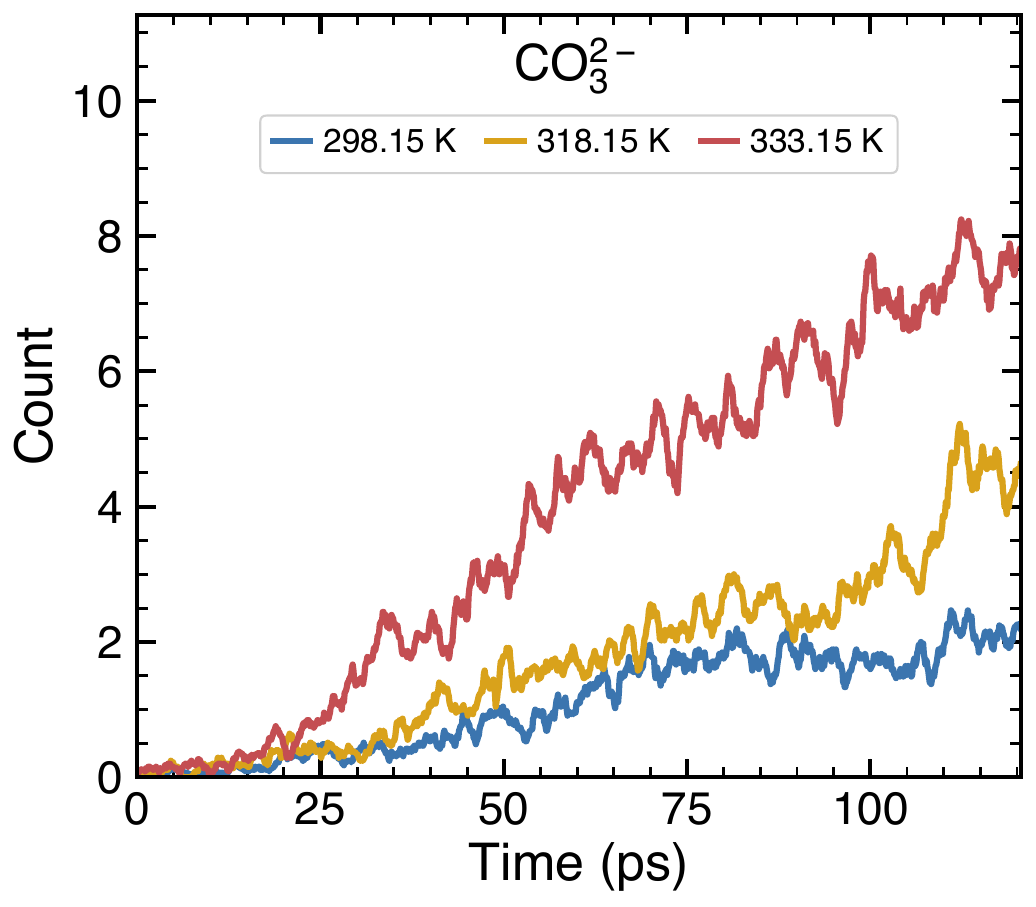}
\caption{\textbf{Time evolution of free carbonate.}
Population of free CO$_3^{2-}$ at 298.15, 318.15, and 333.15~K, averaged
over three independent simulations. Time zero corresponds to the start of
the production stage.}
\label{fig:si_free_carbonate}
\end{figure}

Free carbonate, CO$_3^{2-}$, is observed at all three temperatures in every
trajectory (Fig.~\ref{fig:si_free_carbonate}). Its population increases over
the course of the simulations and is larger at higher temperature throughout,
with the highest values at 333.15~K, followed by 318.15 and 298.15~K. This
ordering is consistent with the temperature dependence of its peak population
reported in the main text.

% ============================================================
\section{Additional Structural Analysis}
% ============================================================

The supplementary structural analyses presented here provide additional
support for the local coordination trends discussed in the main text.
They include the Li--C radial distribution functions, the running
coordination numbers for Li--O, Li--C, and Li--Li correlations, and a
comparison of structural distributions obtained using different definitions
of interphase lithium.

% ============================================================
\subsection{Li--C Correlations}
% ============================================================

\begin{figure}[H]
\centering
\includegraphics[width=0.65\linewidth]{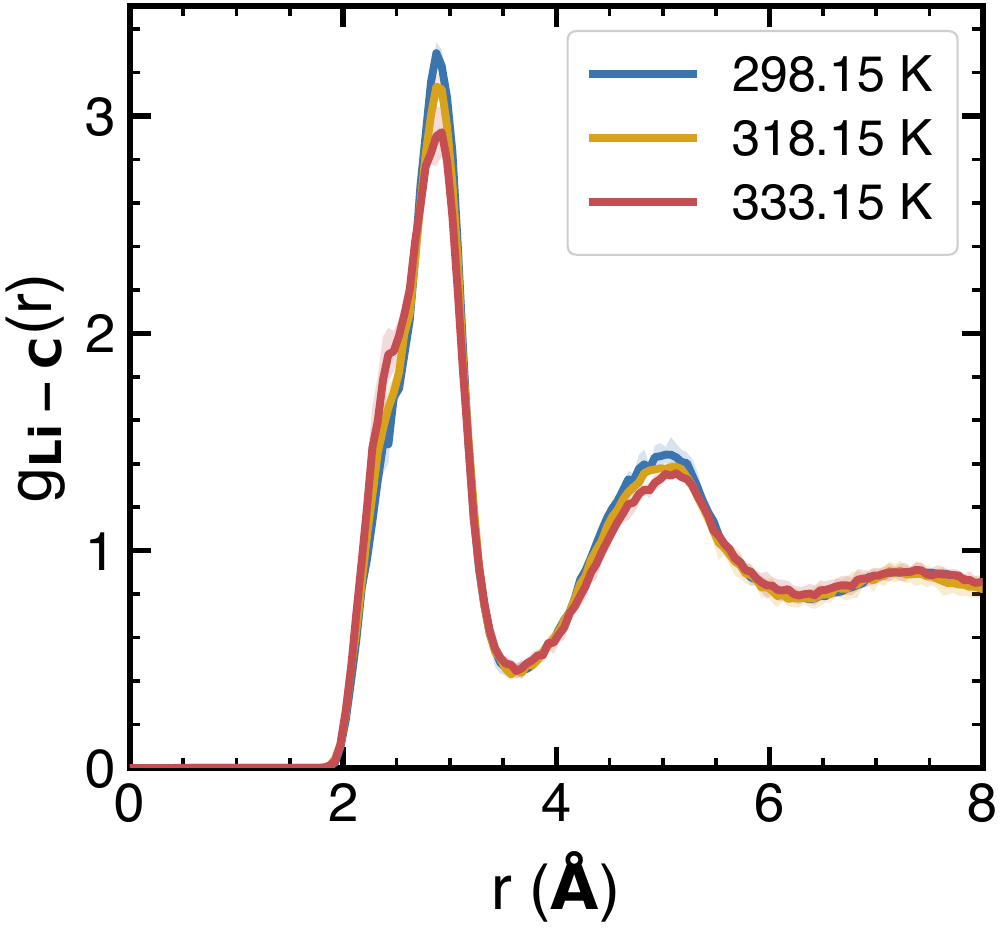}
\caption{\textbf{Temperature dependence of Li--C correlations.}
Li--C radial distribution functions for interphase lithium at 298.15,
318.15, and 333.15~K. The first-shell position and coordination number
remain similar across the investigated temperatures, while the first-peak
amplitude decreases modestly at higher temperature. Shaded regions represent
the standard deviation across three independent simulations.}
\label{fig:si_lic_rdf}
\end{figure}

The Li--C radial distribution functions show relatively small changes across
the investigated temperature range (Fig.~\ref{fig:si_lic_rdf}). The first
maximum occurs at 2.88~\AA\ at 298.15 and 318.15~K and shifts slightly to
2.92~\AA\ at 333.15~K. The corresponding first-shell coordination numbers
are $4.18 \pm 0.10$, $4.15 \pm 0.10$, and $4.17 \pm 0.03$, respectively.

The first-peak height decreases from $3.29 \pm 0.05$ at 298.15~K to
$2.93 \pm 0.11$ at 333.15~K. Despite this reduction in peak amplitude,
the first-shell coordination number remains essentially unchanged. The
temperature dependence of the Li--C distribution therefore does not
correspond to a measurable change in the average number of carbon neighbors
within the first coordination shell.

% ============================================================
\subsection{Running Coordination Numbers}
% ============================================================

\begin{figure}[H]
\centering
\includegraphics[width=\linewidth]{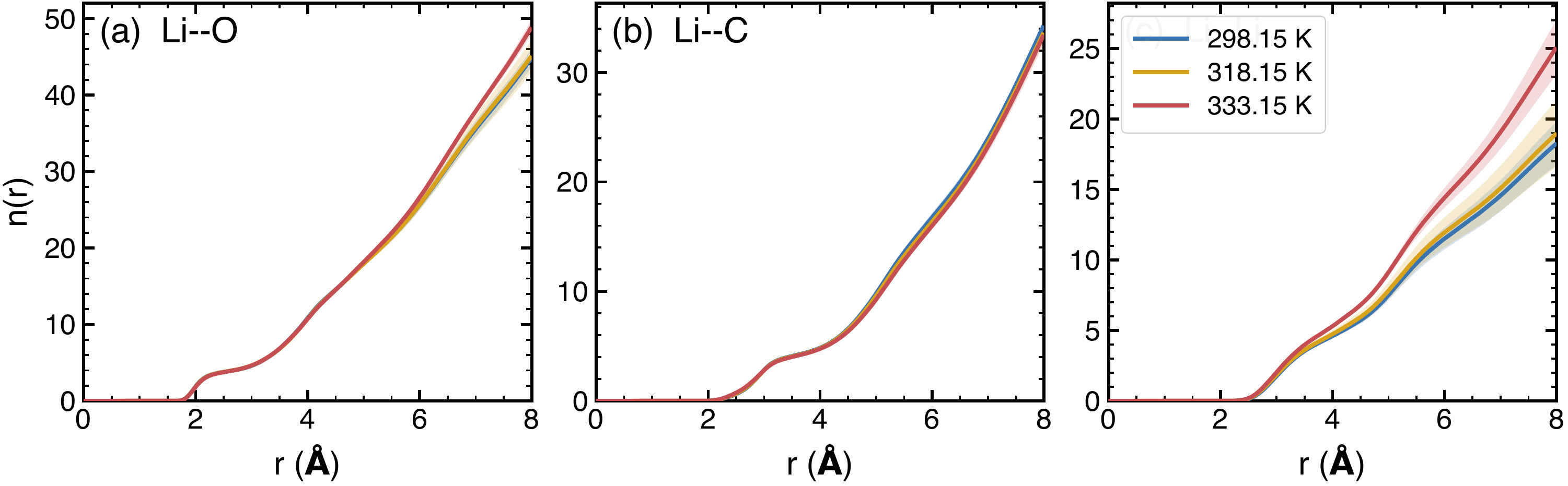}
\caption{\textbf{Running coordination numbers for interphase lithium.}
Running coordination numbers $n(r)$ for (a) Li--O, (b) Li--C, and
(c) Li--Li correlations at 298.15, 318.15, and 333.15~K. The Li--O
and Li--C first-shell coordination remains comparatively stable across
temperature, whereas the Li--Li first-shell coordination increases.
Shaded regions represent the standard deviation across three independent
simulations.}
\label{fig:si_running_cn}
\end{figure}

Figure~\ref{fig:si_running_cn} shows the running coordination numbers
$n(r)$ associated with the Li--O, Li--C, and Li--Li radial distribution
functions. These curves provide the integrated coordination behavior from
which the first-shell coordination numbers reported in the main text were
obtained.

The Li--O curves show similar first-shell behavior at all three temperatures,
consistent with an average coordination of approximately four oxygen atoms
around interphase lithium. The Li--C curves are also similar within the first
coordination shell. In comparison, the Li--Li curves show a larger
temperature dependence, consistent with the increase in first-shell Li--Li
coordination from $4.26 \pm 0.17$ at 298.15~K to $4.97 \pm 0.13$ at
333.15~K.

% ============================================================
\subsection{Sensitivity to the Definition of Interphase Lithium}
% ============================================================

The main analysis identifies interphase lithium using both spatial and local
chemical information. Lithium atoms outside the slab region that have at
least one O or C neighbor within 2.8~\AA\ are classified as interphase
lithium. To examine whether the resulting structural trends are sensitive
to this chemical criterion, the RDF analysis was also performed using the
broader population of all lithium atoms identified as detached from the
metal slab.

\begin{figure}[H]
\centering
\includegraphics[width=\linewidth]{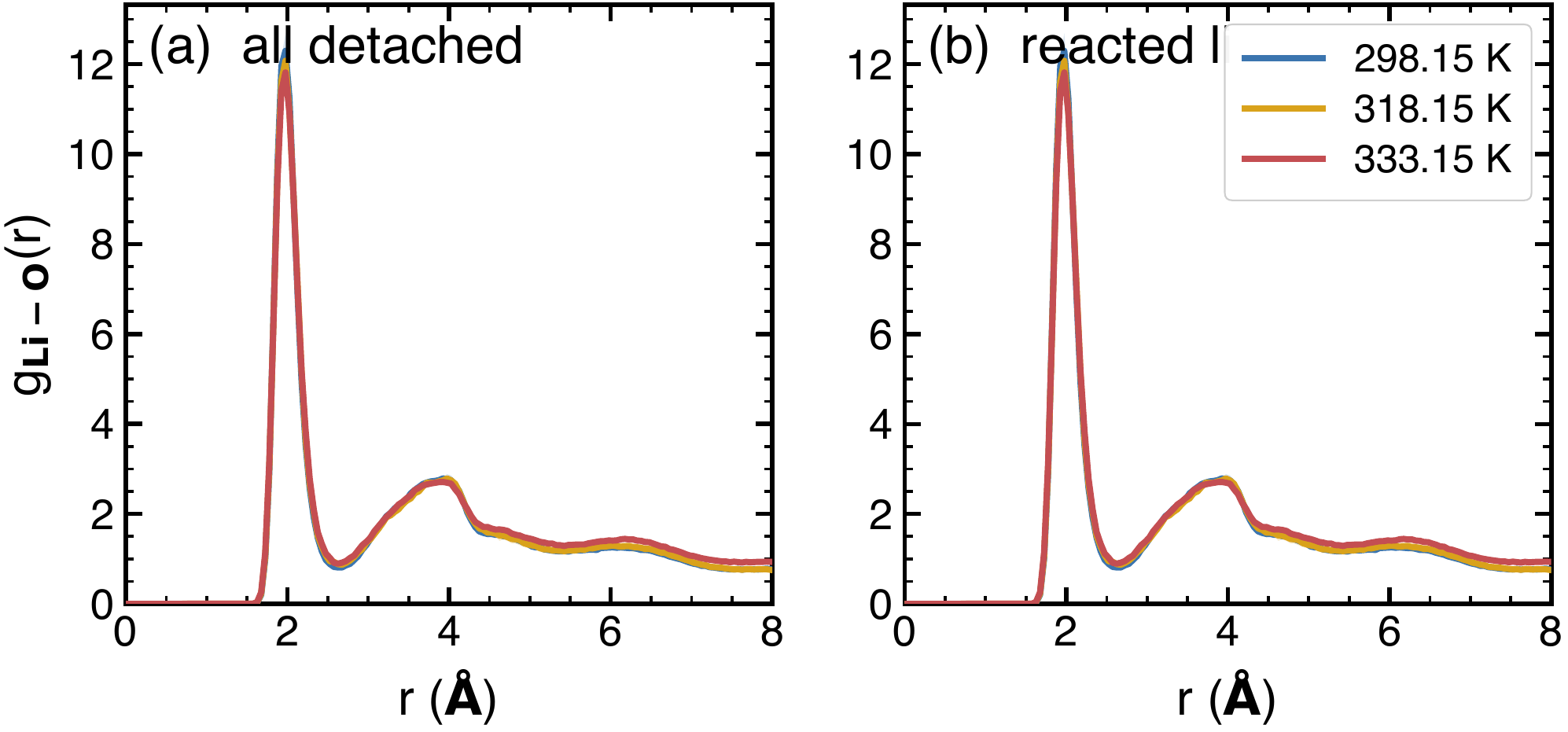}
\caption{\textbf{Sensitivity of the Li--O RDF to the lithium-selection
criterion.}
Comparison of Li--O radial distribution functions calculated using all
lithium atoms detached from the metal slab and the chemically defined
interphase-lithium population at 298.15, 318.15, and 333.15~K.
Shaded regions represent the standard deviation across three independent
simulations.}
\label{fig:si_compare_lio}
\end{figure}

\begin{figure}[H]
\centering
\includegraphics[width=\linewidth]{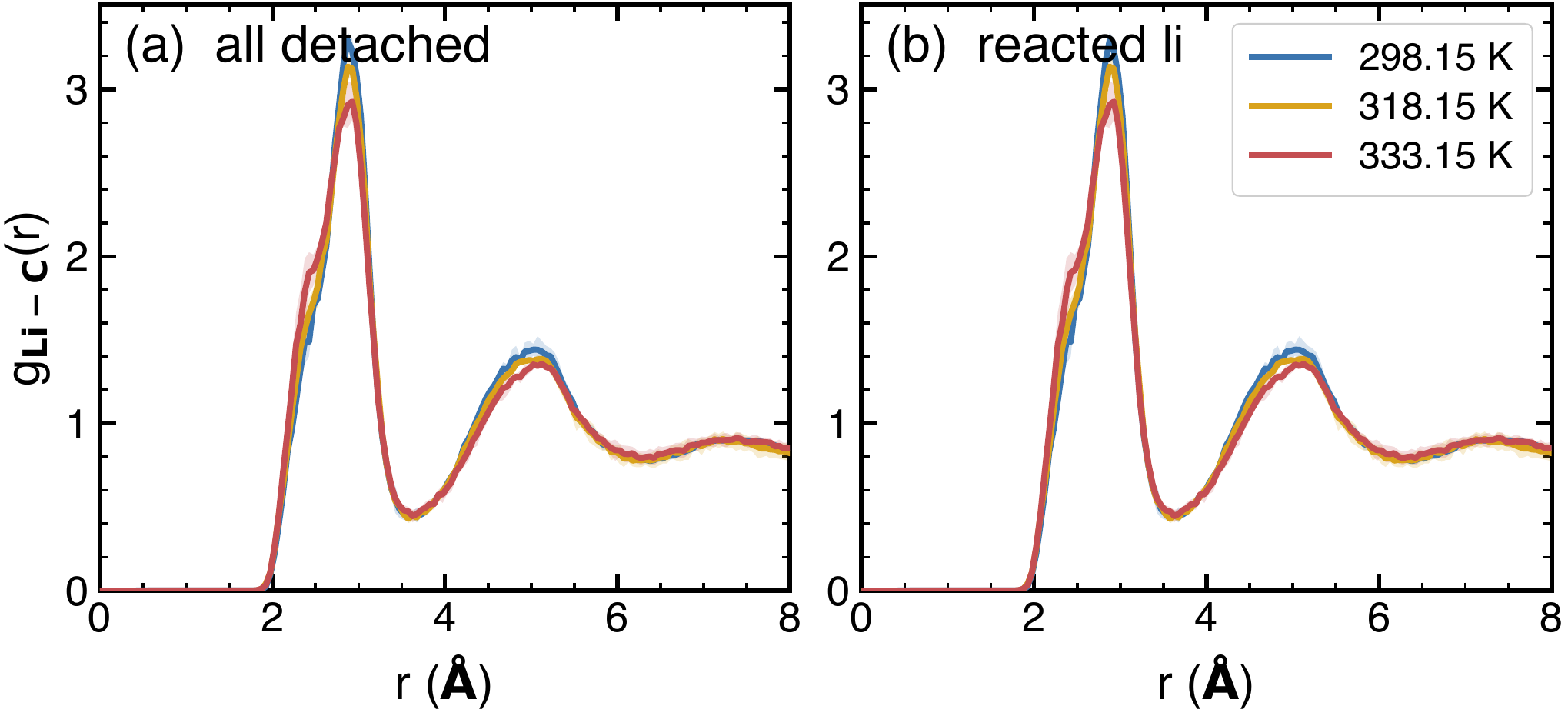}
\caption{\textbf{Sensitivity of the Li--C RDF to the lithium-selection
criterion.}
Comparison of Li--C radial distribution functions calculated using all
lithium atoms detached from the metal slab and the chemically defined
interphase-lithium population at 298.15, 318.15, and 333.15~K.
Shaded regions represent the standard deviation across three independent
simulations.}
\label{fig:si_compare_lic}
\end{figure}

\begin{figure}[H]
\centering
\includegraphics[width=\linewidth]{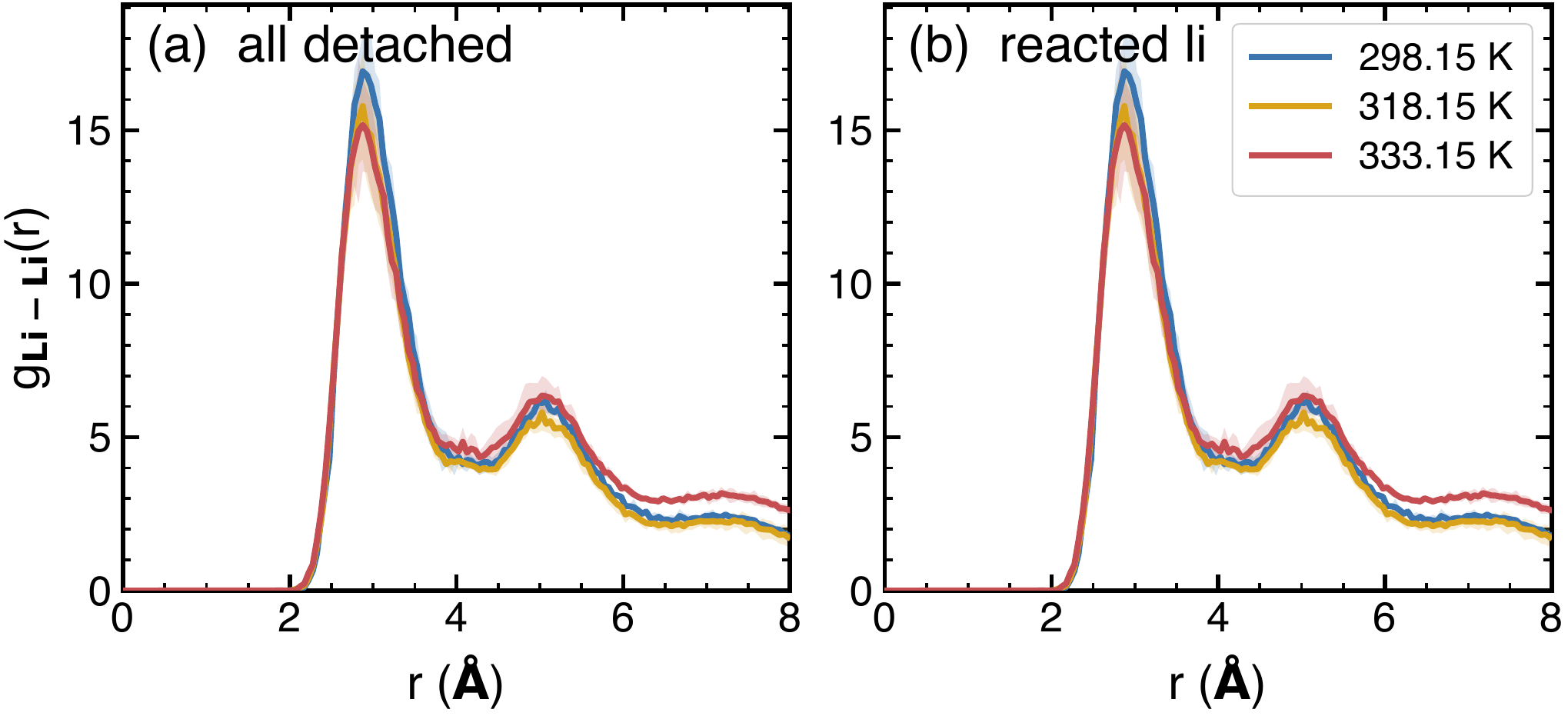}
\caption{\textbf{Sensitivity of the Li--Li RDF to the lithium-selection
criterion.}
Comparison of Li--Li radial distribution functions calculated using all
lithium atoms detached from the metal slab and the chemically defined
interphase-lithium population at 298.15, 318.15, and 333.15~K.
Shaded regions represent the standard deviation across three independent
simulations.}
\label{fig:si_compare_lili}
\end{figure}

Figures~\ref{fig:si_compare_lio}--\ref{fig:si_compare_lili} compare the
resulting distributions for Li--O, Li--C, and Li--Li correlations. This
comparison provides a direct check of the extent to which the local
structural trends depend on the population of lithium atoms included in
the analysis.

% ============================================================

% ============================================================
% REFERENCES
% ============================================================

% Uncomment if the SI contains citations.
%
% \bibliographystyle{unsrtnat}
% \bibliography{bib}